\documentclass[aps,prd,twocolumn,superscriptaddress,nofootinbib,floatfix]{revtex4-2}
\usepackage{graphicx}
\usepackage{amsmath,amssymb}
\usepackage[colorlinks=true,linkcolor=blue,citecolor=blue,urlcolor=blue]{hyperref}
\begin{document}
\title{Damping and growth times of the $f$-mode of rapidly rotating neutron stars in full general relativity}
\author{Prashant Thakur}
\email[Contact author: ]{prashant@yonsei.ac.kr}
\affiliation{Department of Physics, Yonsei University, Seoul 03722, South Korea}
\date{\today}
\begin{abstract}
In a neutron star that spins fast enough, gravitational waves make the fundamental ($f$) mode grow instead of damping it. How fast it grows in a relativistic star has mostly been calculated with a fixed spacetime. We calculate in full general relativity how fast gravitational waves alone damp or drive the counter-rotating $f$-modes with angular indices $\ell=m=2$ and $\ell=m=3$. We use three equations of state, one with hyperons, and stars with nonrotating masses of 1.4 and 1.8~$M_\odot$, from no rotation to near the largest spin. We also calculate the $\ell=m=4$ mode at 1.4~$M_\odot$. Near the largest spin, the $\ell=m=2$ mode grows in 8.3--30 minutes at 1.8~$M_\odot$, but in 26 days to 5.8 years at 1.4~$M_\odot$. In all 18 models where it grows, its rate lies within a factor of two of a single line proportional to the fifth power of the gravitational-wave frequency. For three stars with another equation of state, our growth times agree to about 1\% with an independent calculation in full general relativity, once small frequency differences are accounted for. With a fixed spacetime, the $\ell=m=2$ mode would remain stable in all our models. With the mode from full general relativity as input, the usual quadrupole estimate gives its damping or growth rate within about 10\% in 40 of 48 models, but makes the radiated power and the size of the energy of the mode too large by factors of up to 2.24 and 1.97, respectively. In all our stars, the $\ell=m=3$ mode becomes unstable at a lower spin than the $\ell=m=2$ mode. Near the largest spin, it grows about 30 to 600 times faster at 1.4~$M_\odot$, but 3 to 4 times more slowly at 1.8~$M_\odot$. In the lighter stars, the instability therefore cannot be judged from the $\ell=m=2$ mode alone. Their $\ell=m=4$ mode becomes unstable at a still lower spin, but near the largest spin it grows 6 to 7 times more slowly than the $\ell=m=3$ mode.
\end{abstract}
\maketitle

\section{Introduction}\label{sec:intro}
A neutron star that forms in a supernova or in the merger of two neutron stars can spin very fast, and such violent events make it vibrate \cite{Andersson:2010ufc,Stergioulas:2011gd}. Among its vibrations, the fundamental ($f$) mode is expected to be the most efficient emitter of gravitational waves \cite{Andersson:2010ufc}. Its frequency \cite{Andersson:1996pn} and damping time \cite{Andersson:1997rn,Kokkotas:1999mn,Benhar:2004xg,Lau:2009bu} depend on the mass and radius of the star and on what it is made of, for example hyperons \cite{Pradhan:2022vdf,Rather:2024mtd}. Measuring them would therefore tell us about dense matter \cite{Andersson:2021qdq,Kruger:2021zta}. For rotating stars, simulated observations show that the frequencies of the two quadrupole modes that travel with and against the rotation constrain the spin of the star, even if the mass is poorly known \cite{Volkel:2021gke}. For a sample of stars, these frequencies and measurements of the mass, radius and spin constrain the equation of state (EOS) \cite{Volkel:2022utc,Kruger:2023olj}. A measured damping time would add further information \cite{Volkel:2021gke}.

Normally, the emitted waves damp the mode. In a star that spins fast enough, the same waves make it grow. This Chandrasekhar-Friedman-Schutz (CFS) instability \cite{Chandrasekhar:1970pjp,Friedman:1978hf,Friedman:1978wla,Paschalidis:2016vmz} could limit the spin of a young neutron star and produce observable gravitational waves \cite{Gaertig:2011bm}. Whether it matters in a real star depends on the growth time: the mode must grow faster than viscosity damps it \cite{Lindblom:1995zs}, and before the star has slowed down.

The growth times of the $f$-mode have been calculated in Newtonian \cite{Ipser:1991zz,Lai:1994ke} and post-Newtonian \cite{Shibata:2004ub} gravity. Most calculations for relativistic stars use two simplifications \cite{Gaertig:2010kc,Gaertig:2011bm,Doneva:2013zqa,Passamonti:2012yx,Doneva:2015jba}. First, they keep the spacetime fixed (Cowling approximation \cite{Cowling:1941nqk}), as in earlier calculations of the frequencies and of the onset of the instability \cite{Yoshida:1997wn,Gaertig:2008uz,Kruger:2009nw}. This overestimates the frequencies of nonrotating stars by 10--30\% \cite{Doneva:2015jba,Rather:2024mtd} and puts the onset of the instability at too high a spin \cite{Zink:2010bq}. Where the mode is unstable also in this approximation, its frequency for a distant observer is negative but closer to zero than in full general relativity, so that the frequency of its gravitational waves, which is the size of this frequency, comes out too low (Sec.~\ref{sec:fixed}). This matters strongly, because the growth rate of the $\ell=m=2$ mode, where $\ell$ is the angular number and $m$ the azimuthal number of the mode, rises with about the fifth power of the frequency of these waves (Sec.~\ref{sec:results}). Second, they combine a multipole formula for the radiation \cite{Thorne:1969rba} with a Newtonian-like energy of the mode \cite{Lioutas:2017xtn}. For the $\ell=m=2$ mode, this is the usual quadrupole estimate.

If space is assumed to be conformally flat, the spacetime responds to the motion of the star, but the equations contain no gravitational waves. Such calculations have given frequencies, but no growth times \cite{Yoshida:2012rk,Servignat:2024loh,Jaraba:2026nmq}. In full general relativity (GR), without these simplifications, the onset of the instability and the frequencies of rapidly rotating stars are known for several EOSs \cite{Stergioulas:1997ja,Zink:2010bq,Kruger:2019zuz,Kruger:2020ykw,Kruger:2026iyo} and for quark stars \cite{Chen:2023bxx}. Damping times have long been known for nonrotating stars \cite{Lindblom:1983ps}, and they have been calculated for slowly rotating stars \cite{Kojima:1993zz,Ferrari:2007rc}. For rapidly rotating stars, damping and growth times in full GR were reported only recently, for modes with $m=2$ in one sequence of neutron stars with the APR4 EOS and one sequence of quark stars \cite{Gao:2026lzf}. The authors name the dependence on the EOS as a next step.

Three questions remain open in full GR. First, how do the growth times depend on the mass and on the EOS? Second, how large is the error of the usual quadrupole estimate in a rotating star? For the $r$-mode, a vibration restored by the Coriolis force, the usual leading-order Newtonian formula underestimates the driving by gravitational waves by up to a factor of 2.2 near the largest spin \cite{Thakur:2026jci}. For axisymmetric oscillations of rotating stars, one form of the quadrupole formula gives wave amplitudes that are systematically too small \cite{Shibata:2003aw}. For the $f$-mode, to our knowledge, estimates in which both the radiated power and the energy are calculated from the mode have been compared with full GR only for nonrotating stars \cite{Balbinski:1985zz,Lioutas:2017xtn}. Third, the $\ell=m=3$ mode becomes unstable at a lower spin than the $\ell=m=2$ mode, also in full GR \cite{Zink:2010bq,Kruger:2026iyo}. In the Cowling approximation, the $\ell=m=3$ and $\ell=m=4$ modes dominate the gravitational-wave emission of lighter stars \cite{Passamonti:2012yx,Doneva:2015jaa}. A recent study argues that the $\ell=m=2$ mode grows fastest once it is unstable \cite{Kokkotas:2026ajf}. Which mode grows fastest in full GR?

We calculate the frequencies, damping times and growth times of the counter-rotating $\ell=m=2$ and $\ell=m=3$ $f$-modes, which travel against the rotation when seen from the star, in full GR for three EOSs, one of them with hyperons, and for stars with nonrotating masses of 1.4 and 1.8~$M_\odot$ (Table~\ref{tab:I}). The spin ranges from zero to $\Omega/\Omega_{\rm p}=0.99$, where $\Omega$ is the angular velocity of the star and $\Omega_{\rm p}$ is that of a free particle on a circular, co-rotating orbit at its equator. For the 1.4~$M_\odot$ stars, we also calculate the onset and the growth times of the $\ell=m=4$ mode (Table~\ref{tab:II}). We compare our results with other studies in full GR, and we repeat the calculation of the counter-rotating $\ell=m=2$ and $\ell=m=3$ modes with a fixed spacetime (Sec.~\ref{sec:fixed}). Close to the largest spin, at $\Omega/\Omega_{\rm p}=0.99$, the $\ell=m=2$ mode grows in 8.3--30 minutes in the 1.8~$M_\odot$ stars, but in 26 days to 5.8 years in the 1.4~$M_\odot$ stars, depending on the EOS (Table~\ref{tab:II}). With the mode from full GR as input, the quadrupole estimate gives the damping or growth rate of the counter-rotating $\ell=m=2$ mode to within about 10\% in 40 of 48 models and to within 34\% in the others, although the power that enters it is too large by a factor of up to 2.24 and the size of the energy by a factor of up to 1.97 (Sec.~\ref{sec:quad}). As expected from earlier work \cite{Stergioulas:1997ja,Kruger:2026iyo}, the $\ell=m=3$ mode becomes unstable at a lower spin than the $\ell=m=2$ mode in all our stars (Table~\ref{tab:II}). Close to the largest spin, it grows about 30 to 600 times faster than the $\ell=m=2$ mode in the 1.4~$M_\odot$ stars, but 3 to 4 times more slowly in the 1.8~$M_\odot$ stars (Table~\ref{tab:II}). Section~\ref{sec:method} describes the methodology, Sec.~\ref{sec:results} gives the results, Sec.~\ref{sec:comparison} compares them with other studies, and Sec.~\ref{sec:concl} gives the conclusions. The appendix lists the values for $\ell=m=2$, 3 and 4 and describes three-dimensional (3D) simulations that check the frequency of the co-rotating $\ell=m=2$ mode of one star.

\section{Methodology}\label{sec:method}
\subsection{Equations of state}
We use three EOSs of cold neutron-star matter: SLy4 \cite{Douchin:2001sv} and two relativistic mean-field (RMF) models with density-dependent couplings, one with nucleons only \cite{Malik:2022zol} and one with hyperons \cite{Malik:2022jqc}. For each RMF model, we draw 400 samples from our earlier Bayesian analysis \cite{Thakur:2026smp} and take the one that lies closest to the medians of three quantities: the maximum mass, the radius of the 1.4~$M_\odot$ star, and the radius of the star with the maximum mass. Each difference is measured in units of half the width of the central 90\% interval of that quantity, and the three are added in quadrature. For the hyperonic model, we consider only samples with hyperons at the center of the nonrotating 1.4~$M_\odot$ star. All three EOSs are written as piecewise polytropes with a continuous speed of sound \cite{OBoyle:2020qvf}; the parameters of SLy4 are those of Ref.~\cite{OBoyle:2020qvf}, and those of the two RMF models are given in our public data record \cite{Thakur:2026data}. Their maximum masses without rotation are 2.04~$M_\odot$ (SLy4), 2.11~$M_\odot$ (nucleonic RMF) and 2.03~$M_\odot$ (hyperonic RMF). In the hyperonic model, hyperons make up 18\% of the baryons at the center of the nonrotating 1.8~$M_\odot$ star and 1\% at the center of the nonrotating 1.4~$M_\odot$ star.

\subsection{Rotating stars}
We calculate uniformly rotating stars with the RNS code \cite{Stergioulas:1994ea} on a grid of 1601 radial and 201 angular points. For each EOS, we build two sequences of fixed baryon mass, whose nonrotating members have gravitational masses of 1.4 and 1.8~$M_\odot$ (Table~\ref{tab:I}). Such a sequence describes one star that spins up or down without gaining or losing matter. We call all stars of a sequence by the mass of its nonrotating member, for example 1.8~$M_\odot$ stars. Each sequence contains eight models, from no rotation to $\Omega/\Omega_{\rm p}=0.99$, where $\Omega$ is the angular velocity of the star and $\Omega_{\rm p}$ is that of a free particle on a circular, co-rotating orbit at its equator. A star with $\Omega=\Omega_{\rm p}$ would begin to lose matter at the equator.

\begin{table}[t]
\caption{\label{tab:I}The six sequences of fixed baryon mass $M_{\rm b}$. $M$ and $R$ are the gravitational mass and radius of the nonrotating star. The counter-rotating $\ell=m=2$ $f$-mode, which travels against the rotation when seen from the star, grows above the spin frequency $\nu_{\rm on}$, corresponding to $(\Omega/\Omega_{\rm p})_{\rm on}$. At $\nu_{\rm on}$ it neither grows nor is damped. The largest spin frequency of the sequence, at $\Omega=\Omega_{\rm p}$, is $\nu_{\rm max}$.}
\begin{ruledtabular}
\begin{tabular}{lcccccc}
EOS & $M$ & $M_{\rm b}$ & $R$ & $(\Omega/\Omega_{\rm p})_{\rm on}$ & $\nu_{\rm on}$ & $\nu_{\rm max}$ \\
 & ($M_\odot$) & ($M_\odot$) & (km) & & (Hz) & (Hz) \\
\hline
SLy4 & 1.80 & 2.071 & 11.19 & 0.703 & 1131 & 1233 \\
 & 1.40 & 1.546 & 11.63 & 0.855 & 1018 & 1037 \\
Nucleonic RMF & 1.80 & 2.045 & 12.26 & 0.726 & 1012 & 1092 \\
 & 1.40 & 1.537 & 12.45 & 0.895 & 938 & 947 \\
Hyperonic RMF & 1.80 & 2.037 & 12.69 & 0.729 & 964 & 1041 \\
 & 1.40 & 1.534 & 12.78 & 0.900 & 910 & 919 \\
\end{tabular}
\end{ruledtabular}
\end{table}

\subsection{Perturbation equations}
We solve the linearized Einstein equations in the Hilbert gauge together with the linearized equations of a perfect fluid, in the form given by Kr\"uger and Kokkotas \cite{Kruger:2020ykw}.\footnote{In the coefficient of the $\theta$-derivative of the metric perturbation $\mathcal{M}$ in Eq.~(D36) of the arXiv version (arXiv:2008.04127) of Ref.~\cite{Kruger:2020ykw}, the factor $r$ must read $1/r$, as its dimension requires.} The spacetime is perturbed together with the matter, and the rotation is not assumed to be slow. In a mode, every perturbation has the form
\begin{equation}\label{eq:mode}
\delta Q(t,r,\theta,\phi)={\rm Re}\left[\hat Q(r,\theta)\,e^{2\pi ift+\gamma t+im\phi}\right],
\end{equation}
where $\hat Q$ is its complex amplitude, $f$ is the frequency in the inertial frame, $m>0$ is the azimuthal number, and $\phi$ increases in the direction of the rotation. A positive $\gamma$ means growth and a negative $\gamma$ means damping; $\tau=1/|\gamma|$ is the e-folding time of the amplitude. In the inertial frame, a mode with $f>0$ travels against the rotation, and a mode with $f<0$ travels with it. We study the fundamental ($f$) modes with $\ell=m=2$ and $\ell=m=3$, and for the 1.4~$M_\odot$ stars also with $\ell=m=4$, where $\ell$ is the angular number of the corresponding mode of the nonrotating star. For each $m$, we follow the counter-rotating mode, which travels against the rotation when seen from the star. It has $f>0$ at zero rotation, and $f$ becomes negative when a fast spin carries the mode forward. Tables~\ref{tab:A1} and \ref{tab:A2} list these modes. Table~\ref{tab:A1} also gives the co-rotating $\ell=m=2$ mode, which travels with the rotation when seen from the star. The perturbed matter follows the same EOS as the star. There is therefore no buoyancy, and no gravity ($g$) modes appear.

\subsection{Numerical solution}\label{sec:numerics}
Reference \cite{Kruger:2020ykw} follows the perturbations in time. We look for the modes directly, as was done before with a fixed spacetime \cite{Boutloukos:2006cx}. In full GR, this was done for slowly rotating stars \cite{Kojima:1993zz,Ferrari:2007rc}, with the equations of Kojima \cite{Kojima:1992ie}, and recently, with another method, for rapidly rotating stars \cite{Gao:2026lzf}. Equation~(\ref{eq:mode}) turns the perturbation equations into an eigenvalue problem for $f$ and $\gamma$ on a finite-difference grid in $r$ and $\theta$ with a nominal resolution of up to 7000 radial and 68 angular points, which we solve by inverse iteration. Boundary points and the points that we add far from the star are not counted in these numbers. We identify the $f$-modes by their eigenfunctions and follow them along each sequence; in the nonrotating stars, an independent calculation confirms those with $\ell=2$ and 3 (Sec.~\ref{sec:tests}). To find the onset of the instability, we calculate additional models close to $f=0$, which are listed in our public data record \cite{Thakur:2026data}, and interpolate. The uncertainty of the onsets is the difference between a linear interpolation and one of higher order (cubic for $\ell=2$, quadratic for $\ell=3$ and 4), plus a small allowance for the grid. It is less than 0.0005 in $\Omega/\Omega_{\rm p}$ and less than 0.2~Hz in the spin frequency. Far from the star, only outgoing waves are allowed. Beyond 40 equatorial radii (here and below, distances in equatorial radii are measured in the coordinate $r$ of Ref.~\cite{Kruger:2020ykw}), we therefore turn the radial coordinate into the complex plane \cite{Andersson:1995wu,Blazquez-Salcedo:2015ets}, where outgoing waves are damped. The direction of this turn depends on the sign of $f$. Turned the other way, the same step selects incoming waves, which we need in Sec.~\ref{sec:rates}. The grid ends between 100 and 4900 equatorial radii, farther out for modes of low frequency, whose waves are long. The waves that still reach the edge cause an error. We estimate it from calculations in which the turn has another angle or begins farther out, and it is part of our uncertainty (Sec.~\ref{sec:tests}). As in Ref.~\cite{Kruger:2020ykw}, we use a small artificial dissipation. It keeps our calculation stable at the surface of the star. We calculate with at least three values of it and extrapolate to zero. For four $\ell=m=2$ modes of the 1.4~$M_\odot$ stars, with $|f|$ between 26 and 69~Hz, the smallest values of the dissipation cannot be used on all grids. For these modes, we extrapolate to zero from the three smallest values that can be used on all grids. Their uncertainty is the larger of the usual one (Sec.~\ref{sec:tests}) and the largest difference between this extrapolation and those on single grids (Table~\ref{tab:A1}).

\subsection{Damping and growth rates}\label{sec:rates}
The rates can be tiny, down to $1\times10^{-10}$~s$^{-1}$ at a frequency of 12~Hz (Table~\ref{tab:A1}). A direct reading of the eigenvalue would mix them with numerical errors. We therefore determine them in two ways.

First, we solve every problem twice, once with outgoing and once with incoming waves. The part of the rate that comes from gravitational waves then changes its sign, whereas the artificial dissipation acts in the same way in both cases. The gravitational-wave rate is therefore
\begin{equation}\label{eq:pair}
\gamma=\frac{\gamma_{\rm out}-\gamma_{\rm in}}{2},
\end{equation}
where $\gamma_{\rm out}$ and $\gamma_{\rm in}$ are the rates found with outgoing and with incoming waves. All rates of the $\ell=m=3$ and $\ell=m=4$ modes and of the co-rotating $\ell=m=2$ mode, and 33 of the 48 rates of the counter-rotating $\ell=m=2$ mode, are obtained in this way. We apply Eq.~(\ref{eq:pair}) at each value of the artificial dissipation, before the extrapolation to zero.

Second, for the other 15 rates (note c in Table~\ref{tab:A1}), for which Eq.~(\ref{eq:pair}) is less accurate, we use the balance of energy,
\begin{equation}\label{eq:balance}
\gamma=-\frac{P}{2E}.
\end{equation}
These are mostly the very small rates of the rapidly rotating 1.4~$M_\odot$ stars. Here $P$ is the power of the outgoing gravitational waves. We calculate gauge-invariant functions \cite{Moncrief:1974am} on spheres between 10 and 25 equatorial radii, up to $\ell=4$, and match them to the outgoing solutions of the wave equations of a nonrotating exterior, which we use as an approximation at these distances. This gives the power far away (tested in Sec.~\ref{sec:tests}), although the spheres can lie well inside one wavelength. $E$ is the energy of the mode inside these spheres in the inertial frame, obtained from its canonical energy \cite{Green:2013ica}. Beyond the onset of the instability, $E$ is negative and the mode grows.

In Sec.~\ref{sec:quad}, we test the usual quadrupole estimate for the counter-rotating $\ell=m=2$ mode. It also has the form of Eq.~(\ref{eq:balance}). However, $P$ is taken from the quadrupole formula, with the quadrupole moment of the perturbed energy density \cite{Lioutas:2017xtn}, and $E$ from the kinetic energy $K$ of the fluid in the rotating frame,
\begin{equation}\label{eq:quad}
E=2K\,\frac{f}{f_{\rm r}}.
\end{equation}
Here $f_{\rm r}=f+m\nu$ is the frequency of the mode in the rotating frame, and $\nu=\Omega/2\pi$ is the spin frequency.

\begin{figure*}[t]
\includegraphics[width=0.80\textwidth]{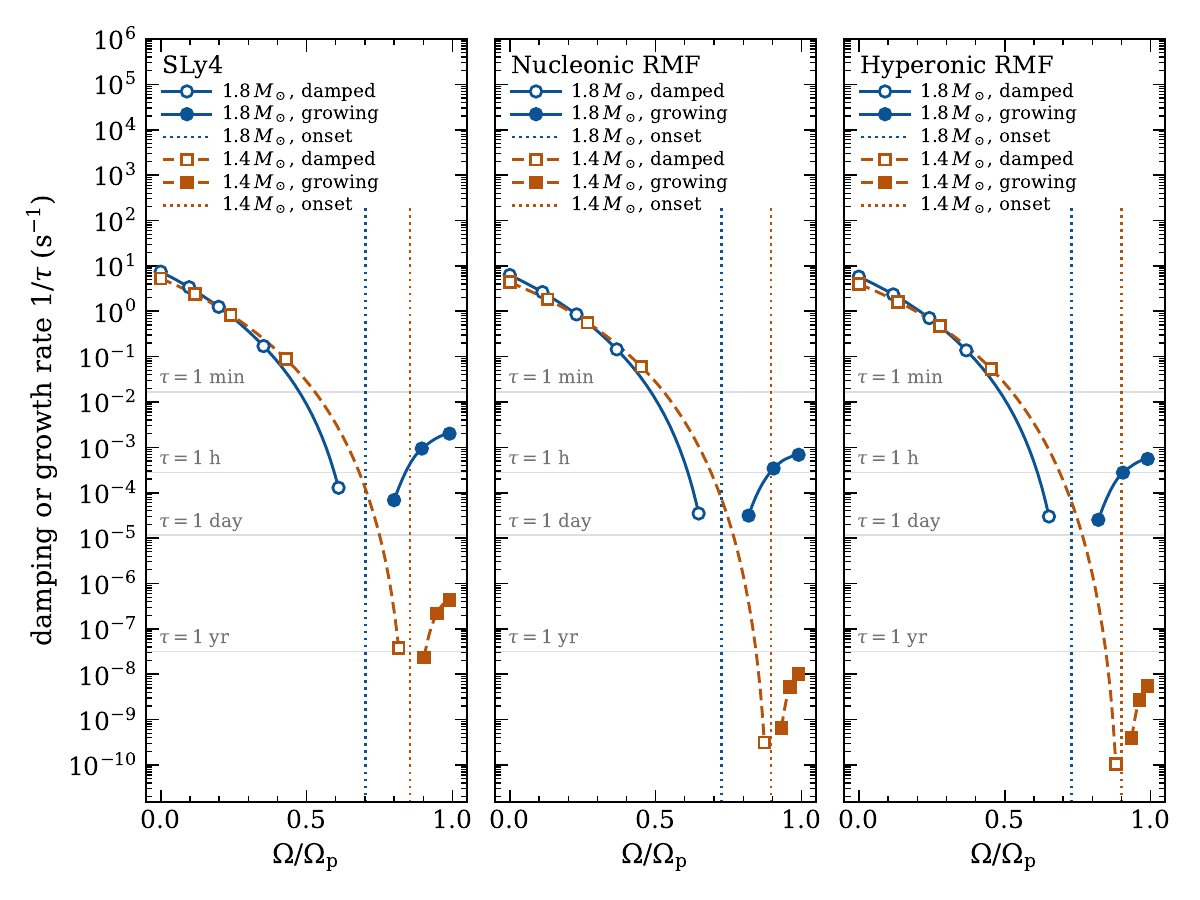}
\caption{\label{fig:1}Damping rates (open symbols) and growth rates (filled symbols) of the counter-rotating $\ell=m=2$ $f$-mode versus $\Omega/\Omega_{\rm p}$, where $\Omega_{\rm p}$ is the orbital angular velocity at the star's equator. Each panel shows one EOS. Dotted vertical lines mark the onset of the instability, and the lines between the points guide the eye. Thin gray horizontal lines mark the times $\tau$ written beside them. Masses refer to nonrotating stars.}
\end{figure*}

\subsection{Tests and accuracy}\label{sec:tests}
Without rotation, an independent one-dimensional calculation with the method of Ref.~\cite{Detweiler:1985zz} gives reference values. In all six nonrotating stars, our frequencies agree with them to 0.03\%, and our rates to 0.054\% for $\ell=2$ and 0.25\% for $\ell=3$. We also calculated the 24 published frequencies of Ref.~\cite{Kruger:2020ykw} for twelve polytropic stars, eleven of which rotate. On the grid used there, all our values agree with the published ones within 9~Hz. On finer grids, the differences are at most 7~Hz in ten of the twelve stars, but reach 11~Hz in star BU9 and 20~Hz in star BUK of Ref.~\cite{Kruger:2020ykw}, the two stars closest to mass loss, where our result changes most with the grid. For our own six sequences, the refinement of the grid shows that the frequencies of the rotating stars are uncertain by less than 1~Hz, even at $\Omega/\Omega_{\rm p}=0.99$. For the twelve $\ell=m=2$ modes with $|f|<70$~Hz (Table~\ref{tab:A1}), the uncertainty is only 0.005--0.025~Hz. Since the rates contain the factor $|f|^5$ (Sec.~\ref{sec:results}), the relative uncertainty of $|f|$ counts five times. This contributes at most 0.3\% to the uncertainty of their rates, for the mode with $|f|=26.5$~Hz, which is uncertain by 0.015~Hz.

Our two ways to obtain the rates agree to 0.2--1.3\% for seven $\ell=m=2$ rates of rotating SLy4 stars at $\Omega/\Omega_{\rm p}=0.352$--0.895 for which both ways are reliable: five of the counter-rotating mode, two of which are growth rates, and two of the co-rotating mode. For one of the smallest rates, that of the counter-rotating $\ell=m=2$ mode of the SLy4 star of 1.4~$M_\odot$ at $\Omega/\Omega_{\rm p}=0.903$ (Table~\ref{tab:A1}), we made a separate calculation in which the turn into the complex plane begins only at 400 equatorial radii and the grid ends at 2200. The power that we obtain close to the star agrees to 1.1\% with the power of the waves between 130 and 390 equatorial radii. In Sec.~\ref{sec:comparison}, we compare our growth times with those of another calculation in full GR. Finally, 3D simulations of the SLy4 star of 1.8~$M_\odot$ at $\Omega/\Omega_{\rm p}=0.895$ with the Einstein Toolkit \cite{Loffler:2011ay} give the frequency of its co-rotating $\ell=m=2$ mode within 0.2\% of our value (Appendix). This difference is smaller than the spread of the four frequencies that we take from each simulation, two from the density and two from the gravitational waves (Appendix). This spread, the difference between the largest and the smallest of the four, is 0.6--0.7\%. The uncertainty of every rate in Table~\ref{tab:A1}, except the four rates with note b (Sec.~\ref{sec:numerics}), combines in quadrature the errors from the radial grid, the angular grid, the artificial dissipation and the outer edge of the grid. The sum also contains the largest difference from the independent calculation without rotation, 0.054\% for $\ell=2$ and 0.25\% for $\ell=3$. For Eq.~(\ref{eq:balance}), it also contains the choice of the spheres and the largest of the seven differences above, 1.3\%. The uncertainties of the $\ell=m=4$ rates in Table~\ref{tab:A2} combine the same four errors of the grids, the dissipation and the outer edge, without a comparison at zero rotation. The values behind these tests are in our public data record \cite{Thakur:2026data}: the results of the one-dimensional calculation, the frequencies of the polytropic stars, the uncertainties of all frequencies in Tables~\ref{tab:A1} and \ref{tab:A2}, and the ratios of the rates from our two ways.

\section{Results}\label{sec:results}
We calculate the counter-rotating $\ell=m=2$ and $\ell=m=3$ $f$-modes and the co-rotating $\ell=m=2$ $f$-mode of 48 models on six sequences of fixed baryon mass, from no rotation to $\Omega/\Omega_{\rm p}=0.99$ (Tables~\ref{tab:I} and \ref{tab:A1}). For the 1.4~$M_\odot$ sequences, we also calculate the onset of the counter-rotating $\ell=m=4$ mode and its growth rate at three high spins, the largest at $\Omega/\Omega_{\rm p}=0.99$ (Tables~\ref{tab:II} and \ref{tab:A2}). Throughout, $f$ is the frequency of the mode in the inertial frame, that is, for a distant observer. It is negative when the mode moves with the rotation, and its size $|f|$ is the frequency of the gravitational waves. The time $\tau$ is the time in which the amplitude of the mode changes by a factor of $e$. The rates $1/\tau$ include only gravitational radiation. Viscosity and superfluid friction can weaken or stop the growth \cite{Lindblom:1995zs,Gaertig:2011bm}, most easily where it is slow. Of the 144 rates in Table~\ref{tab:A1}, 138 have an uncertainty of 2\% or less. Two $\ell=m=3$ rates close to the onset have uncertainties of 2.9\% and 3.4\%. The largest uncertainties, 4.7--15\%, belong to four rates of the counter-rotating $\ell=m=2$ mode of the 1.4~$M_\odot$ stars close to the largest spin (note b in Table~\ref{tab:A1}). All nine $\ell=m=4$ rates have uncertainties below 1\% (Table~\ref{tab:A2}).

\begin{figure}[t]
\includegraphics[width=\columnwidth]{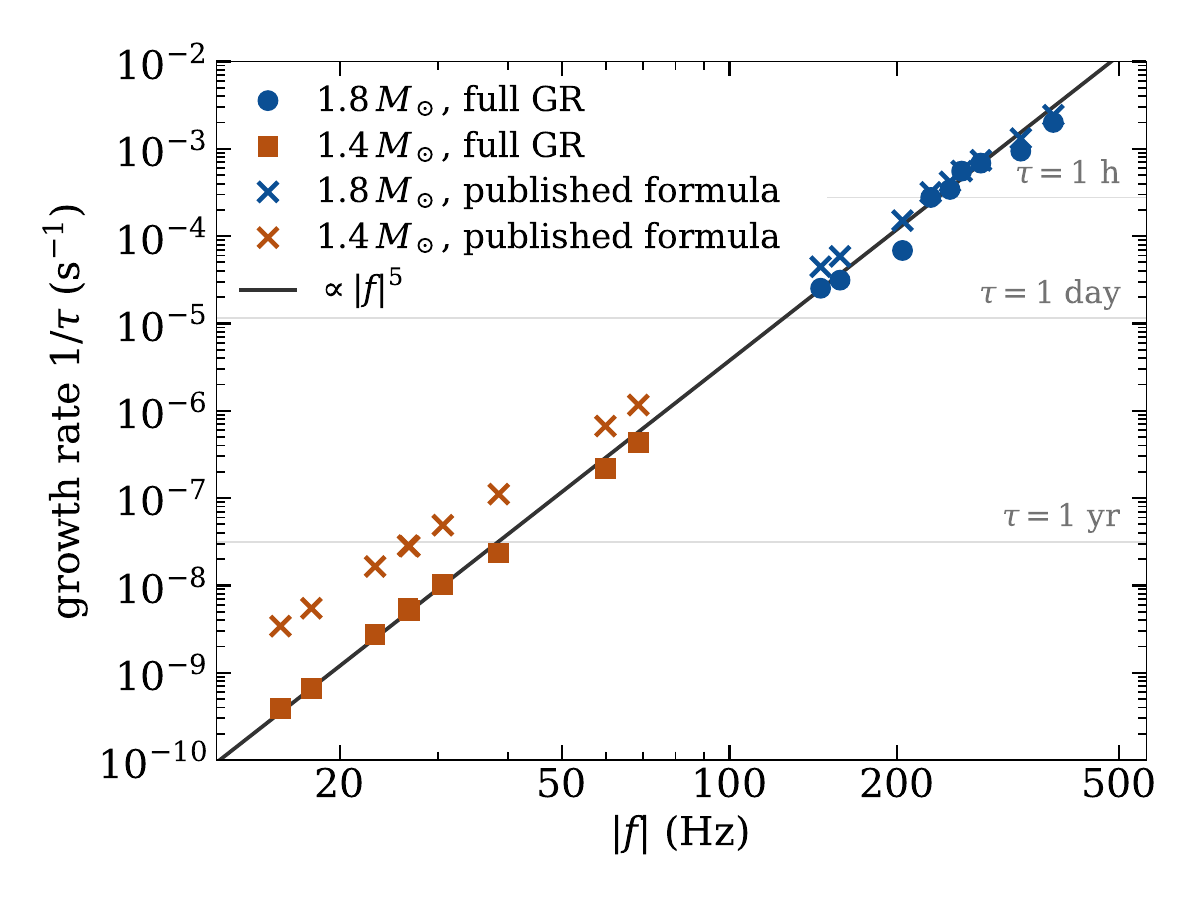}
\caption{\label{fig:2}Growth rates of the unstable counter-rotating $\ell=m=2$ $f$-mode versus gravitational-wave frequency $|f|$ for all three EOSs. Filled symbols show our results in full GR. Crosses (``published formula'') show the formula of Doneva and Kokkotas~\cite{Doneva:2015jba} for the masses, moments of inertia and frequencies of our models; the solid line is $1/\tau=3.75\times10^{-16}\,(|f|/{\rm Hz})^5$~s$^{-1}$. Thin gray horizontal lines mark the times $\tau$ written beside them. The three EOSs have the same symbols. Masses refer to nonrotating stars.}
\end{figure}

\begin{figure*}[t]
\includegraphics[width=0.72\textwidth]{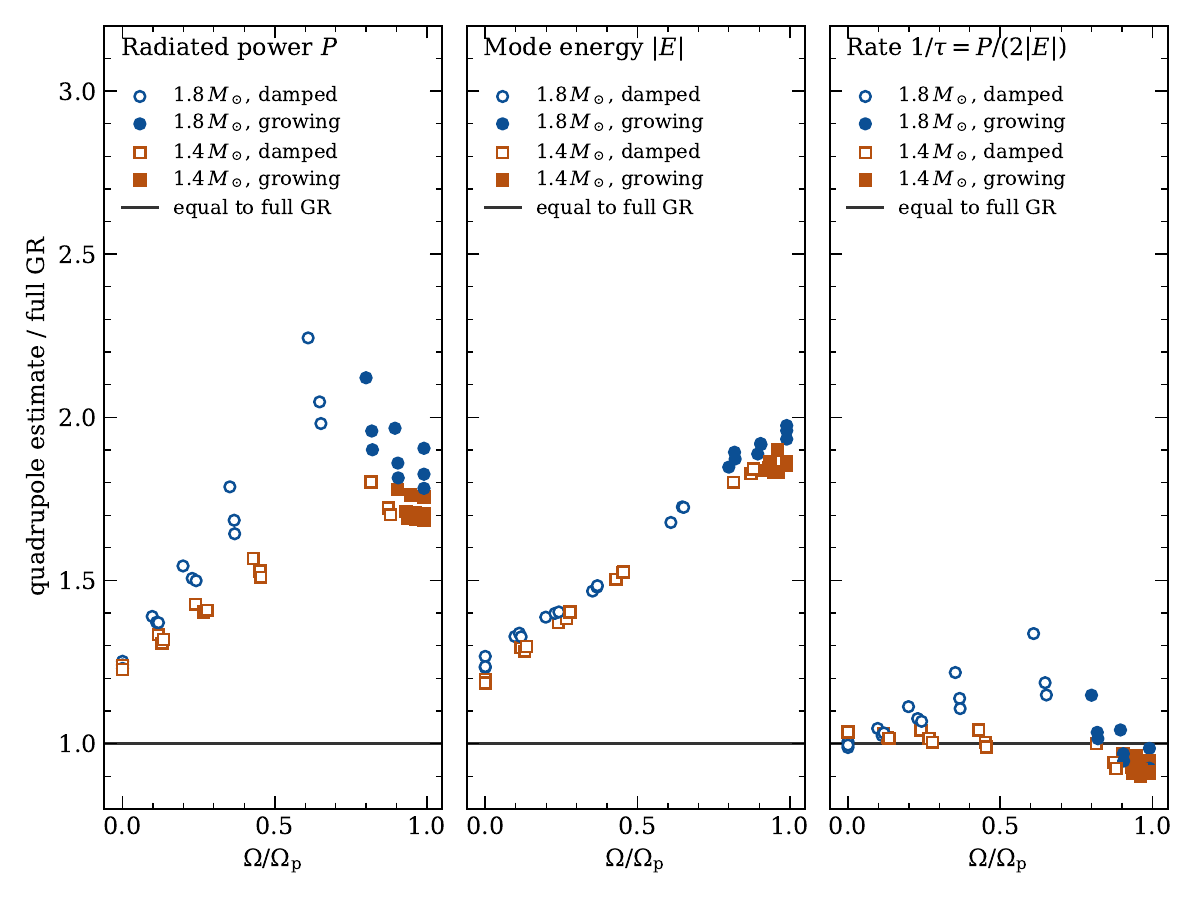}
\caption{\label{fig:3}Radiated power $P$, mode energy $|E|$ and damping or growth rate $1/\tau$ of the counter-rotating $\ell=m=2$ $f$-mode from the quadrupole estimate, divided by their full GR values, versus $\Omega/\Omega_{\rm p}$ for all three EOSs. Open symbols are damped modes and filled symbols are growing modes. The horizontal line marks agreement with full GR. The full GR mode energy is inferred from the full GR power and rate. Symbols show the central values. The three EOSs have the same symbols. Masses refer to nonrotating stars.}
\end{figure*}

\subsection{Damping and growth of the $\ell=m=2$ mode}
In full GR, the unstable $\ell=m=2$ mode grows about 4,600 to 100,000 times faster in our 1.8~$M_\odot$ stars than in our 1.4~$M_\odot$ stars with the same EOS, when both spin close to their limit, at $\Omega/\Omega_{\rm p}=0.99$ (Fig.~\ref{fig:1} and Table~\ref{tab:A1}). At this spin, the growth time is 8.3--30 minutes for the heavier stars, but 26 days to 5.8 years for the lighter ones (Table~\ref{tab:II}). Between our three EOSs, this growth time differs only by a factor of 3.6 for the heavier stars and of about 80 for the lighter ones (Table~\ref{tab:A1}). In our stars, the mass thus matters far more than the EOS. Without rotation, the damping time is 0.13--0.25~s (Table~\ref{tab:A1}). Rotation weakens the damping until it vanishes at the onset of the CFS instability (Fig.~\ref{fig:1}). Table~\ref{tab:I} lists this onset for each sequence: it lies at $\Omega/\Omega_{\rm p}=0.703$--0.729 for the heavier stars and 0.855--0.900 for the lighter ones. Beyond it, gravitational waves make the mode grow. Because the equator widens and $\Omega_{\rm p}$ falls as the star spins up (Table~\ref{tab:A1}), the unstable range is narrow in terms of the spin frequency: it covers the last 77--102~Hz below the largest spin frequency $\nu_{\rm max}$ for the heavier stars, but less than the last 20~Hz for the lighter ones (Table~\ref{tab:I}). The onset follows from the frequency $f=f_{\rm r}-m\nu$, where $f_{\rm r}$ is the frequency of the mode in the rotating frame, that is, seen from the star, and $\nu$ is the spin frequency. Seen from the star, the mode travels against the rotation; seen from far away, a fast spin carries it forward. In our models, $m\nu$ rises with the spin much more than $f_{\rm r}$ changes. The frequency $f$ therefore falls, passes through zero at the onset, and changes its sign (Table~\ref{tab:A1}). Beyond the onset, its size $|f|$ increases again, and the growth rate rises with about the fifth power of $|f|$ (Fig.~\ref{fig:2}). At $\Omega/\Omega_{\rm p}=0.99$, $|f|$ is 261.0--381.2~Hz for the heavier stars, but only 26.5--68.6~Hz for the lighter ones (Table~\ref{tab:II}). The reason is that the heavier stars spin faster at this value of $\Omega/\Omega_{\rm p}$. For the same EOS, the heavier star spins 123--196~Hz faster than the lighter one, so that $m\nu$ in $f=f_{\rm r}-m\nu$ is about 250--390~Hz larger, whereas $f_{\rm r}$ is only about 10--80~Hz larger (Table~\ref{tab:A1}). The co-rotating $\ell=m=2$ mode, also listed in Table~\ref{tab:A1}, is damped in all 48 models, and at $\Omega/\Omega_{\rm p}=0.99$ its damping rate is about 10--15 times that of the nonrotating star. Gravitational waves never make it grow because it always travels with the rotation: $f<0$, and the mode moves forward also when seen from the star. Shorter growth times in heavier stars were found before in the Cowling approximation \cite{Doneva:2015jaa}, which neglects the perturbations of spacetime; the values in full GR for these masses and EOSs are new.

\begin{table*}[t]
\caption{\label{tab:II}Onset and growth of the $\ell=m=2$, $\ell=m=3$ and $\ell=m=4$ instabilities (columns $\ell=2$, $\ell=3$ and $\ell=4$). The $\ell=4$ mode was calculated only for the 1.4~$M_\odot$ stars. Here $M$ is the gravitational mass of the nonrotating star. Each mode grows at spins above its $\nu_{\rm on}$, corresponding to $(\Omega/\Omega_{\rm p})_{\rm on}$. The frequency $f$ and the amplitude growth time $\tau$ are for $\Omega/\Omega_{\rm p}=0.99$, and $f<0$ denotes motion with the rotation in the inertial frame.}
\begin{ruledtabular}
\begin{tabular}{lccccccccccccc}
 & & \multicolumn{3}{c}{$\nu_{\rm on}$ (Hz)} & \multicolumn{3}{c}{$(\Omega/\Omega_{\rm p})_{\rm on}$} & \multicolumn{3}{c}{$f$ (Hz)} & \multicolumn{3}{c}{$\tau$} \\
EOS & $M$ ($M_\odot$) & $\ell=2$ & $\ell=3$ & $\ell=4$ & $\ell=2$ & $\ell=3$ & $\ell=4$ & $\ell=2$ & $\ell=3$ & $\ell=4$ & $\ell=2$ & $\ell=3$ & $\ell=4$ \\
\hline
SLy4 & 1.80 & 1131 & 981 & \ldots & 0.703 & 0.555 & \ldots & $-381.2$ & $-1218.7$ & \ldots & 8.3~min & 31~min & \ldots \\
 & 1.40 & 1018 & 891 & 796 & 0.855 & 0.627 & 0.530 & $-68.6$ & $-690.1$ & $-1415.6$ & 26~d & 23~h & 6.1~d \\
Nucleonic RMF & 1.80 & 1012 & 880 & \ldots & 0.726 & 0.572 & \ldots & $-282.5$ & $-986.1$ & \ldots & 24~min & 77~min & \ldots \\
 & 1.40 & 938 & 821 & 735 & 0.895 & 0.642 & 0.542 & $-30.6$ & $-565.7$ & $-1202.0$ & 3.1~yr & 2.7~d & 18~d \\
Hyperonic RMF & 1.80 & 964 & 839 & \ldots & 0.729 & 0.576 & \ldots & $-261.0$ & $-918.1$ & \ldots & 30~min & 99~min & \ldots \\
 & 1.40 & 910 & 796 & 712 & 0.900 & 0.645 & 0.545 & $-26.5$ & $-536.9$ & $-1148.5$ & 5.8~yr & 3.4~d & 24~d \\
\end{tabular}
\end{ruledtabular}
\end{table*}

\begin{figure*}[t]
\includegraphics[width=0.72\textwidth]{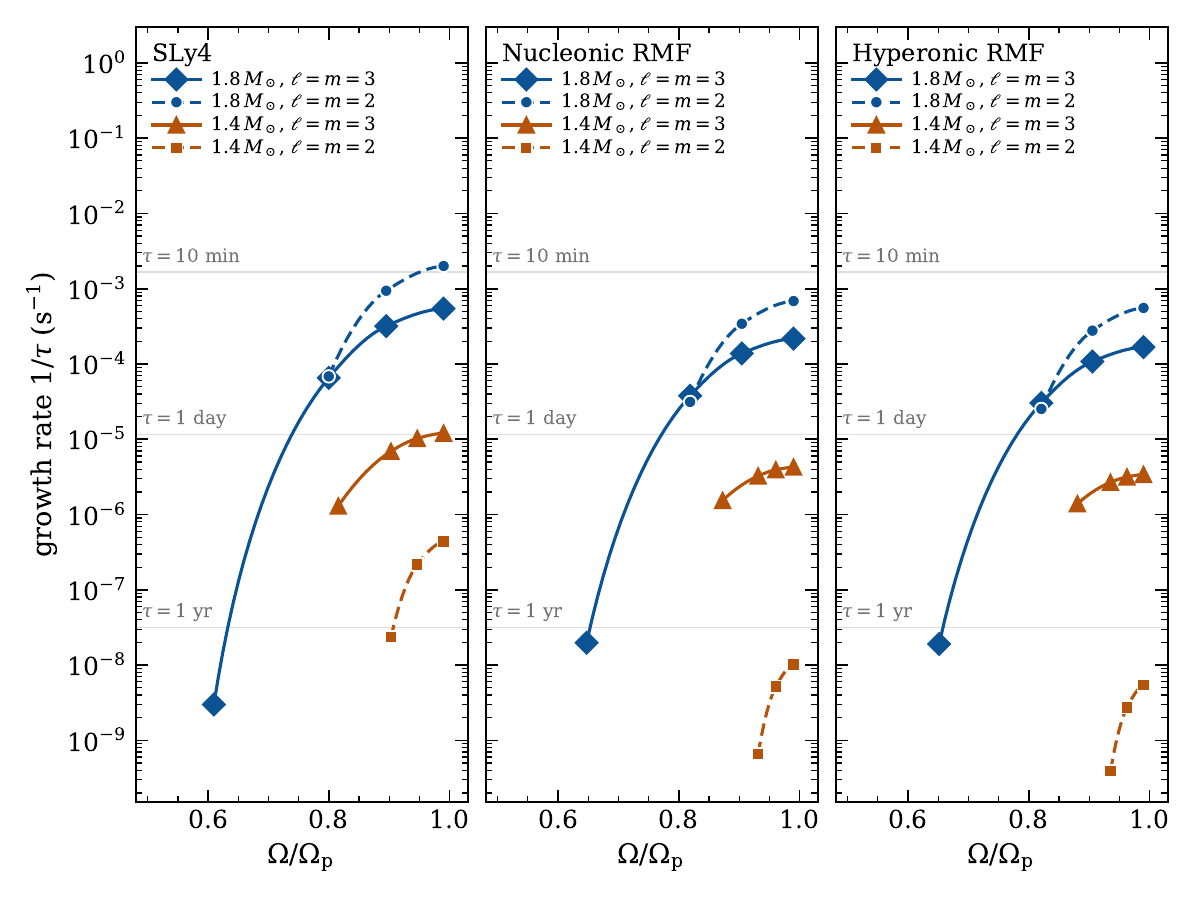}
\caption{\label{fig:4}Growth rates of the unstable $\ell=m=3$ (diamonds and triangles, solid lines) and $\ell=m=2$ (circles and squares, dashed lines) $f$-modes versus $\Omega/\Omega_{\rm p}$, where $\Omega_{\rm p}$ is the orbital angular velocity at the star's equator. Each panel shows one EOS. Masses refer to nonrotating stars, and lines guide the eye. Thin gray horizontal lines mark the times $\tau$ written beside them.}
\end{figure*}

\subsection{One line for the growth of the $\ell=m=2$ mode}
All 18 models with a growing $\ell=m=2$ mode, of both masses and all three EOSs, follow a single line proportional to $|f|^5$ (Fig.~\ref{fig:2}). Their growth rates span almost seven orders of magnitude, from $4\times10^{-10}$ to $2\times10^{-3}$~s$^{-1}$, yet all of them lie within a factor of two of $1/\tau=3.75\times10^{-16}\,(|f|/{\rm Hz})^5$~s$^{-1}$, where the constant is the median of $(1/\tau)/|f|^5$ over the 18 models (Table~\ref{tab:A1}), calculated from the unrounded values. Such a scaling is expected for quadrupole radiation \cite{Lai:1994ke,Kokkotas:2026ajf}: at a given amplitude, the radiated power goes as $|f|^6$, and the size of the energy of the mode in the inertial frame goes as $|f|$ [Eq.~(\ref{eq:quad}), in which $f_{\rm r}$ changes little]. The rate is therefore $|f|^5$ times a factor that depends on the star and on the shape of the mode. Among these 18 models, this factor varies by a factor of 2.4, whereas $|f|$ varies by a factor of 24 (Table~\ref{tab:A1}). The mass and the EOS therefore act on the growth time mainly through $|f|$. The crosses in Fig.~\ref{fig:2} show the formula of Doneva and Kokkotas \cite{Doneva:2015jba}, a fit to modes calculated in the Cowling approximation, evaluated for the masses, moments of inertia (given in our public data record \cite{Thakur:2026data}) and frequencies of our models. These rates are 1.0--2.2 times ours for 1.8~$M_\odot$, but 2.7--8.7 times ours for 1.4~$M_\odot$. The ratio grows towards the onset, because the fitted formula varies there as the fourth power of the frequency and not as the fifth.

\subsection{Test of the quadrupole estimate}\label{sec:quad}
The quadrupole estimate gives the rates of the counter-rotating $\ell=m=2$ mode to within about 10\% for 40 of our 48 models, although the power behind them is too large by a factor of up to 2.24 and the size of the energy by a factor of up to 1.97 (Fig.~\ref{fig:3}; the values of all models are in our public data record \cite{Thakur:2026data}). The eight exceptions are 1.8~$M_\odot$ models between $\Omega/\Omega_{\rm p}=0.2$ and 0.8, where the estimate is 11--34\% too high. In this estimate, the rate is $1/\tau=P/(2|E|)$ [Eq.~(\ref{eq:balance})], where the power $P$ comes from the changing quadrupole moment of the energy density (Sec.~\ref{sec:rates}). The energy of the mode in the rotating frame is taken as twice the kinetic energy of the fluid, without a separate term for the perturbed spacetime, and the factor $|f|/f_{\rm r}$ converts it to $|E|$ in the inertial frame [Eq.~(\ref{eq:quad})]. We apply the estimate to our full GR modes and frequencies, so that only the estimate itself is tested. For comparison, the full GR energy is inferred from the full GR power and rate through $|E|=P\tau/2$. The power is too large in every model: by a factor of 1.23--1.25 without rotation, 1.7--1.9 close to the largest spin, and at most 2.24 (SLy4, 1.8~$M_\odot$, $\Omega/\Omega_{\rm p}=0.610$). In each of the six sequences, the factor is largest in the last of its eight models that lies before the onset of the instability (Fig.~\ref{fig:3}, left panel); we have not studied the cause. The size of the energy is too large as well (middle panel), by a factor that rises from 1.19--1.27 without rotation to 1.85--1.97 at $\Omega/\Omega_{\rm p}=0.99$. In the rate (right panel), these two errors largely cancel: the estimate gives 0.90--1.04 times the full GR rate for 1.4~$M_\odot$ and 0.91--1.34 times for 1.8~$M_\odot$. These ratios are central values; for the four models with the most uncertain rates (Table~\ref{tab:A1}), the comparisons of both the rate and the energy are good only to 4.7--15\%. Once the mode and its frequency are known in full GR, the estimate is therefore useful for the rates. For a given amplitude of the oscillation, however, it overestimates both the radiated power and the energy of the mode.

\subsection{The $\ell=m=3$ and $\ell=m=4$ modes}\label{sec:l3}
In all our stars, the $\ell=m=3$ mode becomes unstable at a lower spin than the $\ell=m=2$ mode. In the 1.4~$M_\odot$ stars it also grows faster at every calculated spin at which both modes are unstable (Fig.~\ref{fig:4}). This is contrary to the expectation that the $\ell=m=2$ mode grows fastest once it is unstable \cite{Kokkotas:2026ajf}. In incompressible Newtonian stars, too, the $m=3$ mode grows faster just beyond the onset of the $m=2$ instability, and more slowly at faster rotation \cite{Lai:1994ke}. Table~\ref{tab:II} compares the onsets of the counter-rotating modes of our stars, and their frequencies and growth times at $\Omega/\Omega_{\rm p}=0.99$. In the 1.4~$M_\odot$ stars, the instability starts at $\Omega/\Omega_{\rm p}=0.627$--0.645 for $\ell=m=3$, but only at 0.855--0.900 for $\ell=m=2$. In spin frequency, the unstable range below $\nu_{\rm max}$ is between 120 and 150~Hz wide for $\ell=m=3$, but less than 20~Hz wide for $\ell=m=2$ (Tables~\ref{tab:I} and \ref{tab:II}). At $\Omega/\Omega_{\rm p}=0.99$, the $\ell=m=3$ mode grows in 23 hours to 3.4 days, about 30 to 600 times faster than the $\ell=m=2$ mode (26 days to 5.8 years). In the 1.8~$M_\odot$ stars, the $\ell=m=3$ mode also starts earlier, at $\Omega/\Omega_{\rm p}=0.555$--0.576 instead of 0.703--0.729. At $\Omega/\Omega_{\rm p}\approx0.8$, however, the two modes grow equally fast to within about 20\%, and at higher spin the $\ell=m=2$ mode grows faster (Fig.~\ref{fig:4} and Table~\ref{tab:A1}), by a factor of 3 to 4 at $\Omega/\Omega_{\rm p}=0.99$.

Two effects mainly decide which of the two modes grows faster. First, $f=f_{\rm r}-m\nu$ is lowered by the shift $m\nu$. At the same spin, this shift is 1.5 times as large for $m=3$ as for $m=2$, but $f_{\rm r}$ is only 1.2--1.4 times as large (from $f$ and $\nu$ in Table~\ref{tab:A1}). The $\ell=m=3$ mode therefore passes through zero at a lower spin, and it has the higher $|f|$ once both modes are unstable. Second, at comparable $|f|$, gravitational radiation drives the $\ell=m=3$ mode much less efficiently: in the 1.8~$M_\odot$ models with $|f|$ between 250 and 300~Hz, which have different spins, its growth rate is smaller than that of the $\ell=m=2$ mode by a factor of more than $10^4$ (Table~\ref{tab:A1}). A general estimate shows the reason: at the same frequency, each additional unit of $\ell$ makes the growth time longer by a factor of about $10^2[c/(\omega R_{\rm e})]^2$, where $c$ is the speed of light, $\omega=2\pi|f|$ and $R_{\rm e}$ is the equatorial radius of the star \cite{Kokkotas:2026ajf}. For 275~Hz and 14~km, this factor is about $1.5\times10^4$. The rate of the $\ell=m=3$ mode goes as $|f|^7$ \cite{Kokkotas:2026ajf} times a factor that depends on the star and the mode, so it grows faster than the $\ell=m=2$ mode only where its $|f|$ is much higher. Among the 24 models in which the $\ell=m=3$ mode grows, its rate divided by $|f|^7$ varies by a factor of 7 (Table~\ref{tab:A1}). At $\Omega/\Omega_{\rm p}=0.99$, its $|f|$ is 3.2 to 3.5 times that of the $\ell=m=2$ mode in the 1.8~$M_\odot$ stars, which is not enough, but about 10 to 20 times in the 1.4~$M_\odot$ stars, which is. At this spin, from the heavier to the lighter star with the same EOS, $|f|$ falls by a factor of about 6 to 10 for the $\ell=m=2$ mode, but only by 1.7 to 1.8 for the $\ell=m=3$ mode (Table~\ref{tab:II}). The curves in Fig.~\ref{fig:4} become flatter towards the largest spin. There, $\Omega_{\rm p}$ falls, so that $\nu$ rises by less than 1\% between $\Omega/\Omega_{\rm p}\approx0.90$ and 0.99, and $|f|$ grows much less than at lower spin (Tables~\ref{tab:I} and \ref{tab:A1}).

That the $\ell=m=3$ and $\ell=m=4$ modes dominate the gravitational-wave emission of lighter stars was found before in the Cowling approximation \cite{Passamonti:2012yx,Doneva:2015jaa}; the growth times in full GR are new. For the 1.4~$M_\odot$ stars, we also calculate the $\ell=m=4$ mode (Tables~\ref{tab:II} and \ref{tab:A2}); Fig.~\ref{fig:4} does not show it. It becomes unstable at a still lower spin, at $\Omega/\Omega_{\rm p}=0.530$ (SLy4), 0.542 (nucleonic RMF) and 0.545 (hyperonic RMF). At $\Omega/\Omega_{\rm p}=0.99$, however, it grows in 6.1, 18 and 24~days, 6 to 7 times more slowly than the $\ell=m=3$ mode, although still 4 to 90 times faster than the $\ell=m=2$ mode. The same two effects explain this. From $\ell=m=2$ to $\ell=m=3$, $|f|$ rises by a factor of about 10 to 20 at this spin, but from $\ell=m=3$ to $\ell=m=4$ only by a factor of about 2.1. This does not make up for the weaker driving of the $\ell=m=4$ mode at the same $|f|$ \cite{Kokkotas:2026ajf}. At the lowest of the three spins of Table~\ref{tab:A2}, the growth time of the $\ell=m=4$ mode is still 39 to 46~days. In an earlier calculation for another star with a fixed spacetime, the $\ell=m=3$ and $\ell=m=4$ modes grow almost equally fast close to the largest spin \cite{Gaertig:2011bm}. In our 1.4~$M_\odot$ stars and in full GR, the $\ell=m=3$ mode is clearly the faster one at $\Omega/\Omega_{\rm p}=0.99$ (Table~\ref{tab:II}).

\begin{figure*}[t]
\includegraphics[width=0.86\textwidth]{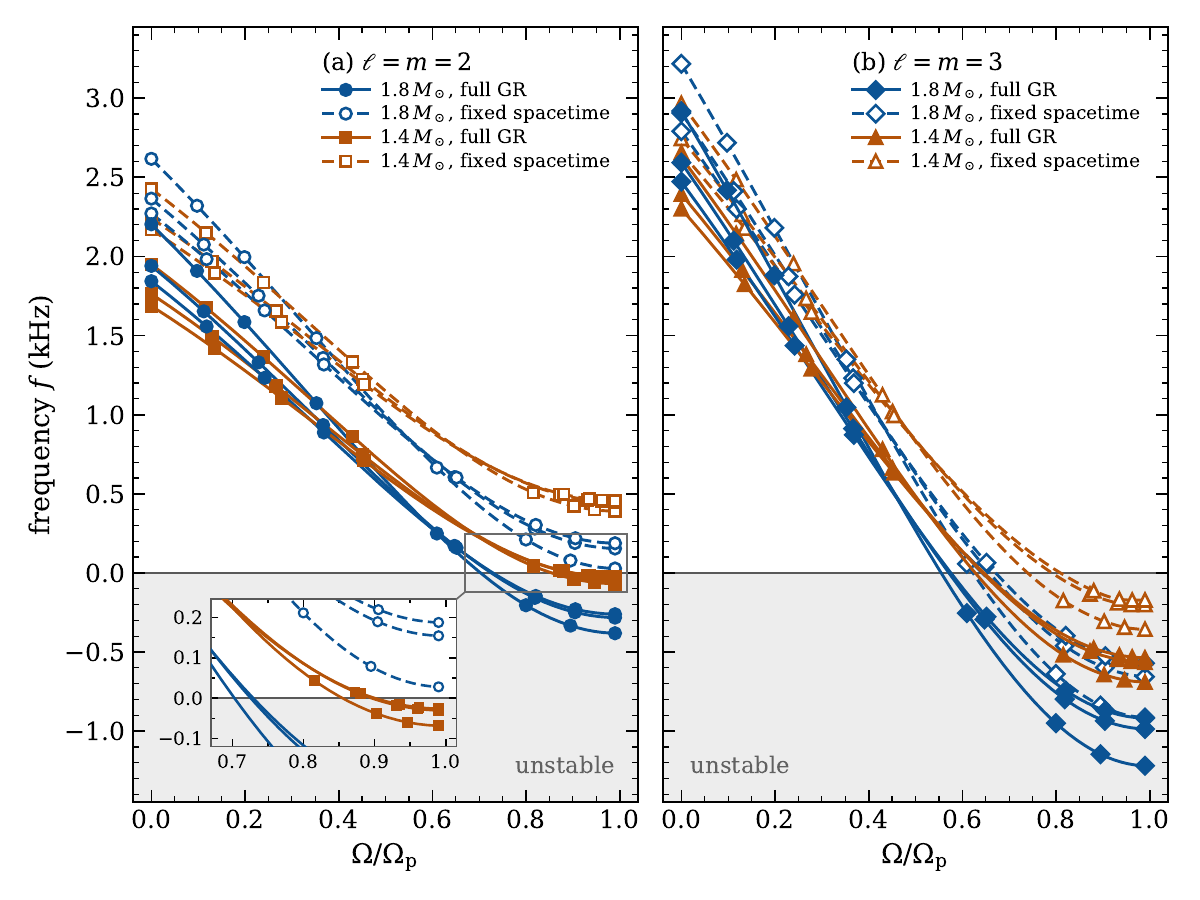}
\caption{\label{fig:cow}Frequency $f$ (in kHz) in the inertial frame of the counter-rotating (a) $\ell=m=2$ and (b) $\ell=m=3$ $f$-modes versus $\Omega/\Omega_{\rm p}$ for all three EOSs, in full GR (solid lines, filled symbols) and with a fixed spacetime (dashed lines, open symbols). Where $f<0$ (shaded), gravitational waves make the mode grow. The inset in (a) shows the range close to $f=0$. Lines between the symbols guide the eye. At zero spin, the three lines of each kind are, from top to bottom, those of SLy4, the nucleonic and the hyperonic RMF EOS. Masses are those of the nonrotating stars.}
\end{figure*}
\section{Comparison with other studies}\label{sec:comparison}
\subsection{Full GR}
For twelve polytropic stars, we compare our frequencies with those of Kr\"uger and Kokkotas \cite{Kruger:2020ykw} in Sec.~\ref{sec:tests}. For our own stars, we compare with the formula of Kr\"uger \cite{Kruger:2026iyo}. It was fitted to frequencies from part of a set of 2114 models with six EOSs in full GR and gives the frequency from the mass, the moment of inertia and the spin of the star. For our 42 rotating models, its root-mean-square (rms) deviation from our frequencies is 20~Hz for the counter-rotating $\ell=m=2$ mode, 13~Hz for the co-rotating one and 95~Hz for the $\ell=m=3$ mode. For the same three modes, the rms of the relative deviations of the frequency in the rotating frame is 1.0\%, 2.5\% and 4.1\%. In all three cases, the rms deviation in Hz is less than the scatter of the formula for the models to which it was fitted, which for the masses of our stars is 34--45, 69--91 and 106--141~Hz, respectively. The frequencies from this formula and their differences from ours are in our public data record \cite{Thakur:2026data} for all 42 models.

To our knowledge, the only other calculation in full GR of how fast gravitational waves drive the $f$-mode of rotating stars is that of Gao and Shibata \cite{Gao:2026lzf}, who use an independent method. Their neutron stars have a baryon mass of 2~$M_\odot$ and a smoothed piecewise-polytropic form of the APR4 EOS \cite{Akmal:1998cf,Read:2008iy}. Because the smoothing is not published, we join the four polytropic pieces with our own smooth transitions and adjust three of the parameters: the constant of the crust, the pressure at the first dividing density of the core (before the smoothing) and the exponent of the second piece of the core. Their values are in our public data record \cite{Thakur:2026data}. Without rotation, our star then has their gravitational mass of 1.743~$M_\odot$, their radius of 11.11~km and their damping time of 0.136~s, and its frequency lies within 1~Hz of their 2196~Hz (Table~\ref{tab:gs}). We also match their spin frequency of 1165.9~Hz at $\chi=0.57$ (ours is 1166.0~Hz), where $\chi=J/M^2$ is the dimensionless spin, $J$ the angular momentum and $M$ the gravitational mass of the rotating star (in units in which the gravitational constant and the speed of light are 1). At the five values of $\chi$ between 0.30 and 0.65 in Table~\ref{tab:gs}, which we did not use to adjust the parameters, the spin frequencies agree to about 0.1\%. We read the values of Ref.~\cite{Gao:2026lzf} for rotating stars from the vector graphics of their Fig.~2. Their spin frequencies follow from the width $4\nu$ of the shaded band in that figure, which, for a given $m$, marks the modes whose frequencies in the rotating frame lie between $-2\nu$ and $2\nu$.

Table~\ref{tab:gs} shows the comparison. From $\chi=0$ to 0.65, the frequencies agree within 2~Hz. By quadratic interpolation of our frequencies at $\chi=0.55$, 0.58 and 0.60, we find the onset of the instability at $\chi=0.5642$, compared with $\chi=0.5638$ in Ref.~\cite{Gao:2026lzf}. The damping times at $\chi=0.30$ agree within 0.5\%, and the growth times at $\chi=0.60$ and 0.65 within 6\%. Close to the onset, the times differ by 13--15\%. There, $|f|$ is so small that a shift of 1.5~Hz changes the rate by this amount, because the rate goes approximately as $|f|^5$ (Sec.~\ref{sec:results}). When we correct for the small differences in $f$ in this way, all times from $\chi=0.30$ to 0.65 agree to about 1\% (last column of Table~\ref{tab:gs}). The formula $1/\tau=3.75\times10^{-16}\,(|f|/{\rm Hz})^5$~s$^{-1}$, which describes the growth rates of our six sequences within a factor of two (Fig.~\ref{fig:2}), gives rates that are 2.0--2.6 times too high for the three stars of Table~\ref{tab:gs} in which the mode grows.

\begin{table*}[t]
\caption{\label{tab:gs}The counter-rotating $\ell=m=2$ mode of stars with a baryon mass of 2~$M_\odot$ and smoothed forms of the APR4 EOS. The first columns give the dimensionless spin $\chi$ and the spin frequency $\nu$ at each $\chi$. The next columns give the frequency $f$ and the damping time ($f>0$) or growth time ($f<0$) $\tau$ of Gao and Shibata \cite{Gao:2026lzf} and of this work. Numbers in parentheses are uncertainties of the last digit, estimated as in Sec.~\ref{sec:tests}. The last column gives the ratio of our time to theirs, multiplied by the fifth power of the ratio of our $|f|$ to theirs, and is calculated from the unrounded values. Our EOS is adjusted to the mass, radius, frequency and damping time of their star at $\chi=0$, where we therefore give no ratio, and to their spin frequency at $\chi=0.57$.}
\begin{ruledtabular}
\begin{tabular}{lccccccc}
 & \multicolumn{2}{c}{$\nu$ (Hz)} & \multicolumn{2}{c}{$f$ (Hz)} & \multicolumn{2}{c}{$\tau$} & \\
$\chi$ & Ref.~\cite{Gao:2026lzf} & This work & Ref.~\cite{Gao:2026lzf} & This work & Ref.~\cite{Gao:2026lzf} & This work & Ratio \\
\hline
0 & 0 & 0 & 2196 & 2195.1 & 0.136~s & 0.136~s & \ldots \\
0.30 & 699.8 & 699.3 & 1050.3 & 1050.6 & 6.57~s & 6.54(1)~s & 1.00 \\
0.55 & 1140.0 & 1140.0 & 51.6 & 53.1 & 239~d & 208(3)~d & 1.00 \\
0.58 & 1178.2 & 1178.4 & $-60.1$ & $-58.5$ & 103~d & 118(2)~d & 1.01 \\
0.60 & 1201.6 & 1202.0 & $-133.0$ & $-131.4$ & 42.8~h & 45.2(2)~h & 0.99 \\
0.65 & 1252.2 & 1253.4 & $-310.2$ & $-308.4$ & 30.0~min & 31.2(2)~min & 1.01 \\
\end{tabular}
\end{ruledtabular}
\end{table*}

\begin{table*}[t]
\caption{\label{tab:fixed}Values of $T/|W|$, the ratio of the rotational energy to the magnitude of the gravitational energy, and the $\ell=m=3$ instability in full GR and with a fixed spacetime. Here $M$ is the gravitational mass of the nonrotating star. The values of $T/|W|$, all in full GR, refer to the onsets of the $\ell=m=2$ and $\ell=m=3$ modes and to $\Omega/\Omega_{\rm p}=0.99$. For the $\ell=m=3$ mode, the table gives $(\Omega/\Omega_{\rm p})_{\rm on}$ in full GR and with a fixed spacetime. At $\Omega/\Omega_{\rm p}=0.99$, it gives $f$ with a fixed spacetime, the growth time $\tau$ in full GR and with a fixed spacetime, and the ratio of the growth time with a fixed spacetime to that in full GR, calculated from the unrounded values. Values in parentheses belong to a second mode (Sec.~\ref{sec:fixed}).}
\begin{ruledtabular}
\begin{tabular}{lcccccccccc}
 & & \multicolumn{2}{c}{$T/|W|$ at onset} & $T/|W|$ & \multicolumn{2}{c}{$(\Omega/\Omega_{\rm p})_{\rm on}$, $\ell=3$} & \multicolumn{4}{c}{$\ell=3$ at $\Omega/\Omega_{\rm p}=0.99$} \\
EOS & $M$ ($M_\odot$) & $\ell=2$ & $\ell=3$ & at 0.99 & full GR & fixed & $f$ (Hz), fixed & $\tau$, full GR & $\tau$, fixed & Ratio \\
\hline
SLy4 & 1.80 & 0.0835 & 0.0555 & 0.1166 & 0.555 & 0.623 & $-914.1$ & 31~min & 2.7~h & 5.2 \\
 & 1.40 & 0.0972 & 0.0649 & 0.1040 & 0.627 & 0.739 & $-355.7$ & 23~h & 77~d & 81 \\
Nucleonic RMF & 1.80 & 0.0891 & 0.0599 & 0.1173 & 0.572 & 0.658 & $-655.6$ & 77~min & 17~h & 13 \\
 & 1.40 & 0.1004 & 0.0679 & 0.1038 & 0.642 & 0.791 & $-200.1$ ($-234.0$) & 2.7~d & 8.4 (3.8)~yr & 1100 (500) \\
Hyperonic RMF & 1.80 & 0.0914 & 0.0618 & 0.1191 & 0.576 & 0.671 & $-571.3$ & 99~min & 34~h & 21 \\
 & 1.40 & 0.1015 & 0.0692 & 0.1045 & 0.645 & 0.809 & $-171.5$ ($-216.9$) & 3.4~d & 22 (7.4)~yr & 2300 (800) \\
\end{tabular}
\end{ruledtabular}
\end{table*}

\subsection{Fixed spacetime}\label{sec:fixed}
To see what full GR changes, we repeat the calculation of the counter-rotating $\ell=m=2$ and $\ell=m=3$ modes for all 48 models, but keep the spacetime fixed (Cowling approximation). The calculation then contains no gravitational waves, and we obtain the rates from the usual multipole estimate \cite{Thorne:1969rba} as in Sec.~\ref{sec:quad}, with the mass quadrupole for $\ell=m=2$ and the mass octupole for $\ell=m=3$. Without rotation, the frequencies agree within 0.03\% with an independent one-dimensional calculation that also keeps the spacetime fixed. We also compare with the co- and counter-rotating $\ell=m=2$ and $\ell=m=3$ modes of five polytropic stars of Zink \textit{et al.} \cite{Zink:2010bq} with a fixed spacetime. Of these 20 frequencies in the rotating frame, 19 agree within 2.3\%, and the counter-rotating $\ell=m=3$ mode of the fastest star differs by 6\%; the values are in our public data record \cite{Thakur:2026data}.

With a fixed spacetime, the frequency of the counter-rotating $\ell=m=2$ mode is too high by 410--480~Hz, almost independently of the spin (Fig.~\ref{fig:cow}). In all 18 models in which the mode grows in full GR, this is more than $|f|$ itself (Table~\ref{tab:A1}). With a fixed spacetime, the mode therefore does not become unstable in any of our six sequences up to $\Omega/\Omega_{\rm p}=0.99$ [Fig.~\ref{fig:cow}(a)]. In full GR, it becomes unstable in all six, and its growth time in the 1.8~$M_\odot$ stars is 8.3--30 minutes close to the largest spin (Table~\ref{tab:II}). Doneva \textit{et al.} \cite{Doneva:2013zqa} found before, for other EOSs, that this mode remains stable in some sequences when the spacetime is fixed. When applied to our stars, the fitting formulas of Refs.~\cite{Doneva:2013zqa,Doneva:2015jba} for the frequency of this mode with a fixed spacetime give no onset in any of the six sequences either; the values are in our public data record \cite{Thakur:2026data}.

The frequency of the counter-rotating $\ell=m=3$ mode is too high by 300--370~Hz (Fig.~\ref{fig:cow}). This mode still becomes unstable, but at $\Omega/\Omega_{\rm p}=0.623$--0.809 instead of 0.555--0.645, and it grows too slowly (Table~\ref{tab:fixed}). At $\Omega/\Omega_{\rm p}=0.99$, its growth time is too long by a factor of 5.2--21 in the 1.8~$M_\odot$ stars. In the 1.4~$M_\odot$ stars, the factor is 81 for SLy4, 1100 or 500 for the nucleonic RMF EOS, and 2300 or 800 for the hyperonic one. The two 1.4~$M_\odot$ RMF stars have two values each, because with a fixed spacetime two neighboring modes share the character of the $f$-mode at $\Omega/\Omega_{\rm p}=0.99$. These modes have $|f|=234.0$ and 200.1~Hz in the nucleonic star and 216.9 and 171.5~Hz in the hyperonic one. The modes at 234.0 and 216.9~Hz stand in parentheses in Table~\ref{tab:fixed} and give the smaller factors, and Fig.~\ref{fig:cow} shows the modes at 200.1 and 171.5~Hz. In the two 1.8~$M_\odot$ RMF stars, a second mode shares this character, too, but it would change the factor only by up to about 26\%; our public data record \cite{Thakur:2026data} lists these second modes. These errors come mainly from the frequency, because the rate of this mode goes approximately as $|f|^7$ (Sec.~\ref{sec:l3}). Indeed, the seventh power of the ratio of the frequency in full GR to that with a fixed spacetime gives each of these factors to within a factor of 1.5. For the counter-rotating $\ell=m=2$ mode, the quadrupole estimate itself is much more accurate: with the modes from full GR, it gives the rate to within about 10\% in 40 of 48 models (Sec.~\ref{sec:quad}).

\subsection{Onset of the instability}
The onset is often given by the ratio $T/|W|$ of the rotational energy to the magnitude of the gravitational energy of the star. In our sequences, it lies at $T/|W|=0.0835$--0.1015 for the $\ell=m=2$ mode and at 0.0555--0.0692 for the $\ell=m=3$ mode, with the higher values in the lighter stars (Table~\ref{tab:fixed}). For stars of fixed baryon mass, the fits of Kr\"uger \cite{Kruger:2026iyo} give 0.086 for $\ell=m=2$ and 0.059 for $\ell=m=3$. The formula of Morsink \textit{et al.} \cite{Morsink:1998db} for the $\ell=m=2$ mode of relativistic stars, obtained in an approximate gauge, gives values that are 14--22\% lower than ours; the values are in our public data record \cite{Thakur:2026data}. In Newtonian gravity, this mode becomes unstable only at $T/|W|\simeq0.14$, almost independently of the EOS \cite{Lai:1994ke}. Our stars reach only 0.10--0.12 at $\Omega/\Omega_{\rm p}=0.99$ (Table~\ref{tab:fixed}), so with the Newtonian value the mode would remain stable, as it does with a fixed spacetime. In our two calculations up to $\Omega/\Omega_{\rm p}=0.99$, the $\ell=m=2$ $f$-mode of our stars becomes unstable only when the spacetime is perturbed together with the matter (Fig.~\ref{fig:cow}).

\section{Conclusions}\label{sec:concl}
We have calculated, in full GR, how fast gravitational waves damp or drive the $\ell=m=2$ and $\ell=m=3$ $f$-modes of rapidly rotating neutron stars, for three EOSs and for stars with nonrotating masses of 1.4 and 1.8~$M_\odot$. For the 1.4~$M_\odot$ stars, we have also calculated the onset and the growth of the $\ell=m=4$ $f$-mode instability (Tables~\ref{tab:II} and \ref{tab:A2}). Close to the largest spin, at $\Omega/\Omega_{\rm p}=0.99$, the $\ell=m=2$ mode grows in 8.3--30 minutes in the 1.8~$M_\odot$ stars, but in 26 days to 5.8 years in the 1.4~$M_\odot$ stars (Table~\ref{tab:II}). In our stars, the mass matters far more than the EOS. The reason is that, near the largest spin, the mode has a much higher frequency $|f|$ for a distant observer in the heavier stars, and the growth rate follows this frequency: all 18 models with a growing $\ell=m=2$ mode lie within a factor of two of a single line, $1/\tau\propto|f|^5$ (Fig.~\ref{fig:2}). An accurate value of $|f|$ therefore already gives a first estimate of the growth time. For the three stars with the APR4 EOS in Sec.~\ref{sec:comparison} in which the mode grows, this estimate is too short by a factor of 2.0--2.6.

The usual quadrupole estimate gives the rate of the $\ell=m=2$ mode to within about 10\% in 40 of our 48 models and to within 34\% in the others (Fig.~\ref{fig:3}, right panel), if the mode and its frequency are taken from full GR. This works only because two errors cancel. For a given amplitude of the oscillation, the estimate makes the radiated power too large by a factor of up to 2.24 and the size of the energy of the mode by a factor of up to 1.97 (Fig.~\ref{fig:3}). The estimate can therefore be used for damping and growth rates, but not for the power that a mode of known amplitude radiates.

In all our stars, the $\ell=m=3$ mode becomes unstable at a lower spin than the $\ell=m=2$ mode (Table~\ref{tab:II}). Close to the largest spin, it grows about 30 to 600 times faster in the 1.4~$M_\odot$ stars, but 3 to 4 times more slowly in the 1.8~$M_\odot$ stars (Fig.~\ref{fig:4}). For the lighter stars, a study of the CFS instability that includes only the $\ell=m=2$ mode therefore misses a faster one. In these stars, the $\ell=m=4$ mode becomes unstable at a still lower spin, but close to the largest spin it grows 6 to 7 times more slowly than the $\ell=m=3$ mode.

\begin{table*}[p]\renewcommand{\thetable}{A1}\renewcommand{\arraystretch}{0.88}
\caption{\label{tab:A1}Frequencies $f$ and rates $\gamma$ of the $f$-modes along the six sequences of Table~\ref{tab:I} for each $\Omega/\Omega_{\rm p}$ and spin frequency $\nu$. $M$ and $R_{\rm e}$ are the gravitational mass and the circumferential equatorial radius of each model; the headings give the rounded masses of the nonrotating stars. The branches are labelled in the rotating frame, while $f<0$ denotes motion with the rotation in the inertial frame. Positive (negative) $\gamma$ means growth (damping) on the time $1/|\gamma|$, $\delta$ is the relative uncertainty of $\gamma$, and $a(n)=a\times10^{n}$.}
\scriptsize
\begin{ruledtabular}
\begin{tabular}{cccc@{\quad}rlc@{\quad}rlc@{\quad}rlc}
 & & & & \multicolumn{3}{c}{$\ell=m=2$, counter-rotating} & \multicolumn{3}{c}{$\ell=m=2$, co-rotating} & \multicolumn{3}{c}{$\ell=m=3$, counter-rotating} \\
$\Omega/\Omega_{\rm p}$ & $\nu$ & $M$ & $R_{\rm e}$ & $f$ & $\gamma$ & $\delta$\rlap{\footnotemark[1]} & $f$ & $\gamma$ & $\delta$\rlap{\footnotemark[1]} & $f$ & $\gamma$ & $\delta$\rlap{\footnotemark[1]} \\
 & (Hz) & ($M_\odot$) & (km) & (Hz) & (s$^{-1}$) & (\%) & (Hz) & (s$^{-1}$) & (\%) & (Hz) & (s$^{-1}$) & (\%) \\
\hline
\multicolumn{13}{l}{SLy4, $1.8\,M_\odot$} \\
0 & 0 & 1.800 & 11.19 & $2203.3$ & $-7.44$ & 0.2 & $-2203.3$ & $-7.44$ & 0.2 & $2919.0$ & $-8.63(-2)$ & 0.4 \\
0.098 & 200 & 1.801 & 11.23 & $1908.7$ & $-3.38$ & 0.06 & $-2465.8$ & $-14.3$ & 0.07 & $2419.0$ & $-2.03(-2)$ & 0.4 \\
0.199 & 400 & 1.804 & 11.34 & $1585.2$ & $-1.25$ & 0.2 & $-2698.1$ & $-25.0$ & 0.1 & $1880.9$ & $-3.07(-3)$ & 0.3 \\
0.352 & 680 & 1.811 & 11.66 & $1072.5$ & $-0.171$ & 0.08 & $-2959.1$ & $-48.2$ & 0.09 & $1046.0$ & $-4.51(-5)$ & 0.5 \\
0.610 & 1045 & 1.830 & 12.74 & $249.2$ & $-1.29(-4)$ & 0.8 & $-3119.0$ & $-94.8$ & 0.1 & $-254.0$ & $+3.00(-9)$ & 3.4 \\
0.800 & 1191 & 1.846 & 14.10 & $-204.4$ & $+6.85(-5)$ & 1.2 & $-3041.3$ & $-116$ & 0.2 & $-949.8$ & $+6.55(-5)$ & 0.4 \\
0.895 & 1223 & 1.851 & 14.96 & $-333.2$ & $+9.41(-4)$ & 0.7 & $-2993.3$ & $-117$ & 0.06 & $-1145.5$ & $+3.19(-4)$ & 0.4 \\
0.990 & 1233 & 1.853 & 15.89 & $-381.2$ & $+2.01(-3)$ & 0.8 & $-2973.7$ & $-115$ & 0.2 & $-1218.7$ & $+5.44(-4)$ & 0.5 \\
\hline
\multicolumn{13}{l}{SLy4, $1.4\,M_\odot$} \\
0 & 0 & 1.399 & 11.63 & $1950.0$ & $-5.28$ & 0.07 & $-1950.0$ & $-5.28$ & 0.07 & $2625.6$ & $-6.21(-2)$ & 0.3 \\
0.117 & 200 & 1.399 & 11.68 & $1675.6$ & $-2.38$ & 0.07 & $-2188.3$ & $-10.0$ & 0.08 & $2144.1$ & $-1.39(-2)$ & 0.3 \\
0.240 & 400 & 1.401 & 11.86 & $1364.4$ & $-0.837$ & 0.09 & $-2389.1$ & $-17.2$ & 0.09 & $1612.9$ & $-1.79(-3)$ & 0.3 \\
0.430 & 676 & 1.407 & 12.38 & $861.5$ & $-8.84(-2)$ & 0.1 & $-2588.5$ & $-31.5$ & 0.08 & $780.6$ & $-1.14(-5)$ & 0.3 \\
0.816 & 1005 & 1.422 & 14.76 & $43.0$ & $-3.76(-8)$\rlap{\footnotemark[3]} & 1.4 & $-2594.4$ & $-53.8$ & 0.1 & $-517.1$ & $+1.30(-6)$ & 0.7 \\
0.903 & 1029 & 1.424 & 15.56 & $-38.5$ & $+2.35(-8)$\rlap{\footnotemark[3]} & 1.4 & $-2570.8$ & $-54.4$ & 0.1 & $-643.4$ & $+6.92(-6)$ & 0.3 \\
0.946 & 1034 & 1.424 & 15.99 & $-59.9$ & $+2.17(-7)$\rlap{\footnotemark[3]} & 1.4 & $-2564.1$ & $-54.4$ & 0.1 & $-676.5$ & $+1.03(-5)$ & 0.4 \\
0.990 & 1037 & 1.424 & 16.44 & $-68.6$ & $+4.37(-7)$\rlap{\footnotemark[3]} & 6.1\rlap{\footnotemark[2]} & $-2561.3$ & $-54.4$ & 0.2 & $-690.1$ & $+1.21(-5)$ & 0.6 \\
\hline
\multicolumn{13}{l}{Nucleonic RMF, $1.8\,M_\odot$} \\
0 & 0 & 1.798 & 12.26 & $1940.4$ & $-6.27$ & 0.4 & $-1940.4$ & $-6.27$ & 0.4 & $2593.0$ & $-7.48(-2)$ & 0.4 \\
0.112 & 200 & 1.799 & 12.31 & $1653.1$ & $-2.64$ & 0.1 & $-2192.6$ & $-12.6$ & 0.07 & $2099.6$ & $-1.51(-2)$ & 0.4 \\
0.229 & 400 & 1.802 & 12.47 & $1330.6$ & $-0.852$ & 0.06 & $-2408.5$ & $-22.6$ & 0.1 & $1559.4$ & $-1.69(-3)$ & 0.3 \\
0.367 & 617 & 1.808 & 12.81 & $934.5$ & $-0.144$ & 0.1 & $-2593.0$ & $-38.5$ & 0.06 & $911.6$ & $-3.73(-5)$ & 0.4 \\
0.647 & 953 & 1.828 & 14.16 & $171.1$ & $-3.49(-5)$ & 1.7 & $-2712.8$ & $-73.9$ & 0.1 & $-294.6$ & $+1.98(-8)$ & 1.7 \\
0.819 & 1060 & 1.840 & 15.53 & $-157.9$ & $+3.13(-5)$ & 1.9 & $-2654.2$ & $-86.6$ & 0.2 & $-797.5$ & $+3.78(-5)$ & 0.4 \\
0.904 & 1084 & 1.844 & 16.36 & $-248.7$ & $+3.43(-4)$ & 1.2 & $-2624.7$ & $-87.5$ & 0.1 & $-934.8$ & $+1.38(-4)$ & 0.3 \\
0.990 & 1092 & 1.845 & 17.26 & $-282.5$ & $+6.86(-4)$ & 0.7 & $-2612.7$ & $-86.3$ & 0.1 & $-986.1$ & $+2.17(-4)$ & 0.3 \\
\hline
\multicolumn{13}{l}{Nucleonic RMF, $1.4\,M_\odot$} \\
0 & 0 & 1.399 & 12.45 & $1762.9$ & $-4.35$ & 0.3 & $-1762.9$ & $-4.35$ & 0.3 & $2393.4$ & $-5.14(-2)$ & 0.3 \\
0.130 & 200 & 1.399 & 12.52 & $1491.6$ & $-1.82$ & 0.1 & $-1995.4$ & $-8.65$ & 0.1 & $1914.4$ & $-9.97(-3)$ & 0.3 \\
0.267 & 400 & 1.402 & 12.74 & $1180.0$ & $-0.563$ & 0.1 & $-2187.0$ & $-15.2$ & 0.08 & $1381.3$ & $-9.78(-4)$ & 0.3 \\
0.451 & 637 & 1.407 & 13.33 & $744.9$ & $-6.00(-2)$ & 0.1 & $-2347.3$ & $-26.3$ & 0.06 & $660.8$ & $-5.90(-6)$ & 0.4 \\
0.873 & 933 & 1.421 & 16.25 & $15.4$ & $-3.13(-10)$\rlap{\footnotemark[3]} & 1.5 & $-2347.7$ & $-43.7$ & 0.06 & $-494.4$ & $+1.54(-6)$ & 0.9 \\
0.931 & 943 & 1.422 & 16.84 & $-17.8$ & $+6.56(-10)$\rlap{\footnotemark[3]} & 1.6 & $-2339.0$ & $-44.0$ & 0.1 & $-545.7$ & $+3.26(-6)$ & 0.5 \\
0.961 & 946 & 1.422 & 17.15 & $-26.6$ & $+5.18(-9)$\rlap{\footnotemark[3]} & 9.5\rlap{\footnotemark[2]} & $-2336.5$ & $-44.1$ & 0.07 & $-559.5$ & $+3.93(-6)$ & 0.6 \\
0.990 & 947 & 1.422 & 17.48 & $-30.6$ & $+1.02(-8)$\rlap{\footnotemark[3]} & 15\rlap{\footnotemark[2]} & $-2335.4$ & $-44.2$ & 0.1 & $-565.7$ & $+4.27(-6)$ & 0.8 \\
\hline
\multicolumn{13}{l}{Hyperonic RMF, $1.8\,M_\odot$} \\
0 & 0 & 1.798 & 12.69 & $1843.5$ & $-5.79$ & 0.1 & $-1843.5$ & $-5.79$ & 0.1 & $2472.5$ & $-6.96(-2)$ & 0.3 \\
0.118 & 200 & 1.799 & 12.75 & $1557.5$ & $-2.35$ & 0.2 & $-2090.7$ & $-11.9$ & 0.07 & $1979.9$ & $-1.30(-2)$ & 0.3 \\
0.242 & 400 & 1.803 & 12.94 & $1232.8$ & $-0.707$ & 0.1 & $-2297.7$ & $-21.5$ & 0.1 & $1436.2$ & $-1.26(-3)$ & 0.3 \\
0.368 & 588 & 1.808 & 13.29 & $887.6$ & $-0.137$ & 0.1 & $-2448.7$ & $-34.5$ & 0.1 & $872.5$ & $-3.73(-5)$ & 0.3 \\
0.652 & 909 & 1.827 & 14.71 & $159.1$ & $-3.00(-5)$\rlap{\footnotemark[3]} & 1.3 & $-2555.6$ & $-65.8$ & 0.1 & $-277.4$ & $+1.91(-8)$ & 2.9 \\
0.821 & 1010 & 1.839 & 16.09 & $-145.7$ & $+2.53(-5)$\rlap{\footnotemark[3]} & 1.3 & $-2505.9$ & $-76.5$ & 0.08 & $-743.5$ & $+3.04(-5)$ & 0.4 \\
0.905 & 1033 & 1.842 & 16.93 & $-229.7$ & $+2.77(-4)$\rlap{\footnotemark[3]} & 1.4 & $-2481.4$ & $-77.4$ & 0.09 & $-870.6$ & $+1.08(-4)$ & 0.5 \\
0.990 & 1041 & 1.844 & 17.84 & $-261.0$ & $+5.56(-4)$ & 1.0 & $-2471.6$ & $-76.4$ & 0.1 & $-918.1$ & $+1.68(-4)$ & 0.4 \\
\hline
\multicolumn{13}{l}{Hyperonic RMF, $1.4\,M_\odot$} \\
0 & 0 & 1.399 & 12.78 & $1687.0$ & $-3.99$ & 0.1 & $-1687.0$ & $-3.99$ & 0.1 & $2301.1$ & $-4.72(-2)$ & 0.3 \\
0.135 & 200 & 1.400 & 12.86 & $1417.2$ & $-1.61$ & 0.1 & $-1917.4$ & $-8.09$ & 0.1 & $1823.3$ & $-8.57(-3)$ & 0.3 \\
0.278 & 400 & 1.402 & 13.11 & $1106.1$ & $-0.468$ & 0.1 & $-2106.2$ & $-14.4$ & 0.07 & $1290.3$ & $-7.40(-4)$ & 0.3 \\
0.454 & 618 & 1.407 & 13.68 & $709.3$ & $-5.37(-2)$ & 0.08 & $-2252.5$ & $-24.2$ & 0.09 & $631.8$ & $-5.24(-6)$ & 0.4 \\
0.881 & 906 & 1.421 & 16.68 & $12.1$ & $-1.04(-10)$\rlap{\footnotemark[3]} & 1.4 & $-2266.5$ & $-40.5$ & 0.08 & $-476.7$ & $+1.39(-6)$ & 0.8 \\
0.935 & 915 & 1.421 & 17.24 & $-15.6$ & $+3.90(-10)$\rlap{\footnotemark[3]} & 1.6 & $-2260.1$ & $-40.7$ & 0.1 & $-519.9$ & $+2.68(-6)$ & 0.5 \\
0.963 & 917 & 1.422 & 17.54 & $-23.1$ & $+2.74(-9)$\rlap{\footnotemark[3]} & 1.7 & $-2258.3$ & $-40.8$ & 0.07 & $-531.6$ & $+3.17(-6)$ & 0.5 \\
0.990 & 918 & 1.422 & 17.84 & $-26.5$ & $+5.48(-9)$\rlap{\footnotemark[3]} & 4.7\rlap{\footnotemark[2]} & $-2257.5$ & $-40.9$ & 0.1 & $-536.9$ & $+3.41(-6)$ & 0.7 \\
\end{tabular}
\end{ruledtabular}
\footnotetext[1]{Includes in quadrature the largest difference from an independent code for nonrotating stars, $0.054\%$ for $\ell=2$ and $0.25\%$ for $\ell=3$.}
\footnotetext[2]{Extrapolated from larger values of the dissipation; for this rate and its $\delta$, see Sec.~\ref{sec:numerics}.}
\footnotetext[3]{Rate from the energy balance, Eq.~(\ref{eq:balance}). All other rates are from Eq.~(\ref{eq:pair}).}
\end{table*}

For the three stars with the APR4 EOS in which the $\ell=m=2$ mode grows, our growth times agree to about 1\% with those of Gao and Shibata \cite{Gao:2026lzf} in full GR when the small differences in frequency are taken into account (Table~\ref{tab:gs}). With a fixed spacetime, the $\ell=m=2$ mode does not become unstable in any of our six sequences up to $\Omega/\Omega_{\rm p}=0.99$ [Fig.~\ref{fig:cow}(a)]. The $\ell=m=3$ mode still grows, but close to the largest spin it grows too slowly, by factors of 5.2 to 21 in the 1.8~$M_\odot$ stars and of 81 to 2300 in the 1.4~$M_\odot$ stars (Table~\ref{tab:fixed}). The perturbation of the spacetime must therefore be included to obtain reliable onsets and growth times of the $f$-mode.

Our rates contain only gravitational radiation. In a real star, friction (viscosity and superfluid friction) and temperature decide whether a mode grows \cite{Lindblom:1995zs,Gaertig:2011bm}, and friction stops it most easily where the growth is slow, as in our 1.4~$M_\odot$ stars. One of our EOSs contains hyperons. Their bulk viscosity can completely suppress the instability of the $r$-mode, which gravitational waves can drive as well \cite{Andersson:1997xt,Friedman:1997uh}, in stars with cores cooler than a few times $10^9$~K \cite{Lindblom:2001hd}; in one calculation, complete suppression holds between about $2\times10^8$ and $3\times10^9$~K \cite{Jyothilakshmi:2022hys}. The same calculation is needed for the $f$-mode of our hyperonic stars. In a newborn star, the frequency of the $f$-mode changes while the star loses its neutrinos and cools; calculations without rotation give a lower frequency in the hottest stages than in the cold star \cite{Ferrari:2002ut,Thakur:2025qwl}. Because the onset and the growth rate depend strongly on the frequency of the mode, the growth must be followed while the star cools. For conditions relevant to the hot remnant of a merger, the absorption of emitted neutrinos can greatly weaken the damping by bulk viscosity \cite{Thakur:2026kmo}. The next steps are to include friction and the temperature of the star, and to find out how large the unstable modes become before they stop growing. The amplitude at which the growth stops was studied for Newtonian stars \cite{Ou:2004vj,Passamonti:2011eh,Pnigouras:2015bwa,Pnigouras:2016gun}. For relativistic stars, upper limits on this amplitude were found with a fixed spacetime \cite{Kastaun:2010vw}.

\begin{acknowledgments}
P. T. is supported by a National Research Foundation of Korea (NRF) grant funded by the Korean government (MSIT) (No.~RS-2024-00457037). P. T. was also supported in part by the Yonsei University Research Fund (Yonsei University Frontier Fellowship for Postdoctoral Researchers) in 2025. This work was supported by the National Supercomputing Center at KISTI (KSC-06-2026-CRE-10640). P.~T. thanks OpenAI for free access to its models through the ChatGPT for Academic Researchers program. The AI assistants Claude Code by Anthropic, Codex by OpenAI and Antigravity by Google helped write and check the codes and the text. The author takes full responsibility for the content.
\end{acknowledgments}

\section*{Data availability}
The data that support the findings of this article are publicly available \cite{Thakur:2026data}. The data package of Ref.~\cite{Thakur:2026data} is also at \url{https://github.com/prashantstar123/fmode-growth-times-data} and reproduces every figure and table from the data with one command.

\appendix*
\setcounter{table}{1}\renewcommand{\thetable}{A\arabic{table}}\renewcommand{\theHtable}{A\arabic{table}}
\setcounter{figure}{0}\renewcommand{\thefigure}{A\arabic{figure}}\renewcommand{\theHfigure}{A\arabic{figure}}
\section{Values of all models and three-dimensional simulations}
\subsection{Values of all models}
Table~\ref{tab:A1} lists the frequencies and rates of the $f$-modes of all models: the counter-rotating and the co-rotating $\ell=m=2$ mode and the counter-rotating $\ell=m=3$ mode. It also gives the spin frequency, the gravitational mass and the equatorial radius of each star. Table~\ref{tab:A2} gives the frequencies and rates of the counter-rotating $\ell=m=4$ mode of the 1.4~$M_\odot$ stars at three high spins of each sequence. A positive rate means growth and a negative rate means damping. The uncertainty of each rate, except the four rates with note b, combines the errors that are described in Sec.~\ref{sec:tests}. For these four, see Sec.~\ref{sec:numerics}.

\begin{table}[t]
\caption{\label{tab:A2}Counter-rotating $\ell=m=4$ mode of the stars with a nonrotating mass of 1.4~$M_\odot$ at three high spins of each sequence: $\Omega/\Omega_{\rm p}$, spin frequency $\nu$, frequency $f$, rate $\gamma$, and relative uncertainty $\delta$ of the rate. Notation as in Table~\ref{tab:A1}.}
\begin{ruledtabular}
\begin{tabular}{lccccc}
EOS & $\Omega/\Omega_{\rm p}$ & $\nu$ (Hz) & $f$ (Hz) & $\gamma$ (s$^{-1}$) & $\delta$ (\%) \\
\hline
SLy4 & 0.816 & 1005 & $-1184.5$ & $+2.97(-7)$ & 0.3 \\
 & 0.903 & 1029 & $-1353.2$ & $+1.20(-6)$ & 0.1 \\
 & 0.990 & 1037 & $-1415.6$ & $+1.91(-6)$ & 0.3 \\
Nucleonic RMF & 0.873 & 933 & $-1103.8$ & $+2.87(-7)$ & 0.3 \\
 & 0.931 & 943 & $-1173.7$ & $+5.31(-7)$ & 0.2 \\
 & 0.990 & 947 & $-1202.0$ & $+6.45(-7)$ & 0.4 \\
Hyperonic RMF & 0.881 & 906 & $-1064.1$ & $+2.50(-7)$ & 0.3 \\
 & 0.935 & 915 & $-1123.8$ & $+4.26(-7)$ & 0.2 \\
 & 0.990 & 918 & $-1148.5$ & $+4.89(-7)$ & 0.9 \\
\end{tabular}
\end{ruledtabular}
\end{table}

\begin{figure}[t]
\includegraphics[width=\columnwidth]{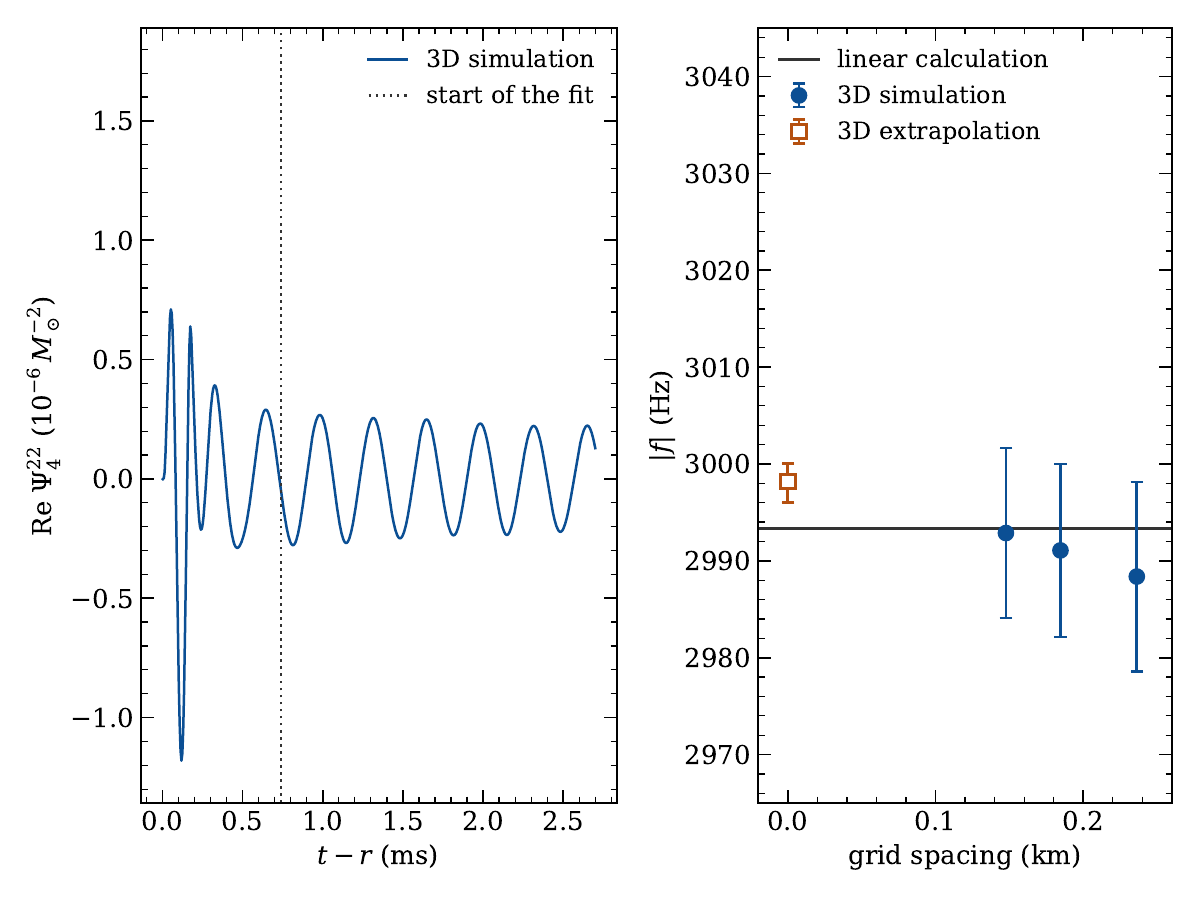}
\caption{\label{fig:A1}Three-dimensional (3D) simulations of the SLy4 star with nonrotating mass $1.8\,M_\odot$ at $\Omega/\Omega_{\rm p}=0.895$. The left panel shows the gravitational-wave signal at the finest resolution and a radius of $r=89$~km: the real part of the $\ell=m=2$ component $\Psi_4^{22}$ of the Weyl scalar (in units in which the gravitational constant and the speed of light are 1) versus the retarded time $t-r$ in ms. The dotted line marks the start of the fit. The right panel shows $|f|$ of the co-rotating $\ell=m=2$ $f$-mode versus the grid spacing; the horizontal line is our linear calculation. Blue circles are the means of four frequencies, and the length of each blue bar is the difference between the largest and the smallest of the four. The orange square is the value extrapolated to zero spacing, and the orange bar spans extrapolations of first and second order.}
\end{figure}

\subsection{Three-dimensional simulations}
To test our frequencies with a different method, we simulated the SLy4 star of 1.8~$M_\odot$ at $\Omega/\Omega_{\rm p}=0.895$ with the Einstein Toolkit \cite{Loffler:2011ay}, which solves the nonlinear equations of GR and of the fluid in three dimensions. The initial star of the simulations agrees with that of the linear calculation within 0.1\% in mass, radius and angular velocity \cite{Thakur:2026data}. Such simulations have long been used to find the frequencies of the modes of single stars \cite{Font:2001ew}. At the start, we gave the fluid a weak $\ell=m=2$ push, with velocities below 0.2\% of the speed of light. We followed the star for 3.0~ms in three runs, on grids with spacings of 0.236, 0.185 and 0.148~km inside the star. In this time, the co-rotating $\ell=m=2$ mode completes nine periods, but the counter-rotating mode only one. We therefore compare the co-rotating mode. For each grid, we take the mean of the frequencies in four signals: the oscillation of the density at two radii inside the star (5.9 and 10.3~km) and the gravitational waves at two radii outside (89 and 133~km). We fit a sum of four damped oscillations to each signal and take the strongest one that travels with the rotation and lies within 15\% of the frequency of our linear calculation. Every fit starts 0.74~ms after the beginning of the signal, after the burst that follows the push (dotted line in the left panel of Fig.~\ref{fig:A1}), and uses the signal from there to its end. We fixed this start before we analyzed these three runs. On each grid, the largest and the smallest of these four frequencies differ by 18--20~Hz (0.6--0.7\%; blue bars in the right panel of Fig.~\ref{fig:A1}). They come from the two density signals, whereas the two gravitational-wave signals agree within 0.3~Hz (values in Ref.~\cite{Thakur:2026data}). The means of $|f|$ are 2988.4, 2991.1 and 2992.9~Hz for the three spacings (blue circles). A fit of $|f|=f_0+Ah^p$ to the unrounded values of these three means and spacings, where $h$ is the grid spacing, gives the order $p=1.3$ and the extrapolation to zero spacing $f_0=2998.2$~Hz (orange square). With the two finest grids, orders 1 and 2 give 3000.1 and 2996.1~Hz (orange bar). Our linear calculation gives $|f|=2993.3$~Hz (horizontal line, and Table~\ref{tab:A1}). The extrapolated value of the simulations therefore agrees with it within 0.2\%. This difference is smaller than the spread of the four frequencies on each grid. The data of the simulations are public \cite{Thakur:2026data}.

\end{document}